\documentclass{article}
\usepackage{iclr2027_conference,times}

\usepackage{amsmath}
\usepackage{amsthm}
\usepackage{amssymb}
\usepackage{booktabs}
\usepackage{multirow}
\usepackage{xcolor}
\usepackage{graphicx}
\usepackage{hyperref}

\definecolor{mydarkred}{rgb}{0.6,0,0}
\definecolor{mydarkgreen}{rgb}{0,0.6,0}
\hypersetup{
    colorlinks=true,
    linkcolor=mydarkred,
    citecolor=mydarkgreen
}

\usepackage{cleveref}
\usepackage{url}
\usepackage{xspace}
\usepackage{caption}
\usepackage{makecell}

\usepackage{amsmath,amsfonts,bm}

\def\eqref#1{equation~\ref{#1}}

\def\1{\bm{1}}

\DeclareMathAlphabet{\mathsfit}{\encodingdefault}{\sfdefault}{m}{sl}
\SetMathAlphabet{\mathsfit}{bold}{\encodingdefault}{\sfdefault}{bx}{n}

\theoremstyle{plain}
\newtheorem{proposition}{Proposition}
\newtheorem*{proposition*}{Proposition}
\newtheorem{lemma}{Lemma}
\newtheorem{corollary}{Corollary}
\theoremstyle{definition}
\newtheorem{assumption}{Assumption}
\Crefname{assumption}{Assumption}{Assumptions}
\theoremstyle{remark}
\newtheorem{remark}{Remark}

\newcommand{\aaf}{\vspace*{-6pt}}

\newcommand{\sysname}{\textsc{Dissent}\xspace}

\title{Why Memorize When You Can Mutate? \\Stateless Defense Against Black-Box Adversarial Attacks via Learned Model Diversity}

\author{Guoming Wu, Lannan Luo, Qiang Zeng$^{*}$\\
George Mason University\\
$^{*}$Corresponding author
}

\iclrfinalcopy 

\begin{document}

\maketitle
\lhead{Preprint}

\begin{abstract}
Stateful defenses detect query-based black-box attacks by looking for patterns in past requests. But those patterns come from generating an adversarial example, not from using it. An example that fools a fixed, deterministic classifier once, even if crafted on another model, fools it every time. Randomized defenses make such reuse less reliable, but an attacker can average out the randomness using Expectation over Transformation (EOT). We present \textsc{Dissent}, a stateless defense that uses model mutation to limit adversarial transferability. Simply switching models offers little protection if the same perturbations fool them all. We therefore learn a distribution of diverse model variants that share fewer vulnerabilities, using Bayesian low-rank adaptation (LoRA) of a frozen backbone. The variants are trained to agree on clean inputs, and each learns to predict the correct label on adversarial examples crafted against the others. Each query is answered by one independently sampled variant in a single forward pass, without voting or aggregation. Even an adaptive attacker who uses EOT faces a transfer problem: an example that fools the mean may still fail on the variant that answers the next query. We analyze this setting in a linear model, deriving the probability that an example optimized against the exact mean margin fools a freshly sampled variant. We evaluate \textsc{Dissent} against standard query attacks on CIFAR-10 and ImageNet, and against EOT and transfer attacks on CIFAR-10. With ResNet-50 on CIFAR-10, averaging 30 responses per point instead of one reduces conditional robust accuracy under Square Attack only from 62.8\% to 59.5\%. In the same setting, the strongest randomized baseline, Adv-BNN, retains 23.1\%. On CIFAR-10, \textsc{Dissent} also achieves the highest robust accuracy among the compared defenses on examples transferred from surrogate models.

\end{abstract}

\section{Introduction}
\label{sec:intro}

An attacker makes a small change to a photograph of a dog, and an image classification service labels it a cat. Such adversarial examples can be crafted without access to the model's parameters, in two common ways \citep{practical_black,nes,square}.  The attacker can try hundreds of edits against the service, called \emph{query-based attacks}.  Alternatively, the attacker can find the same edit on a surrogate model, called \emph{transfer-based attacks}, in which case the misclassified image may be the first query the service ever sees.

Stateful defenses exploit the query-based attacker's need to make repeated queries by keeping a history of past requests. Blacklight matches input fingerprints, and Query Provenance Analysis (QPA) links related requests to detect attacks in progress~\citep{blacklight,qpa}. The history, however, must be stored and checked on every request, and a service running on several replicas must either route related queries together or share this state. 
Furthermore, as earlier stateful work acknowledges~\citep{sd,blacklight}, even a complete history at the target cannot reveal a transfer-based attack~\citep{practical_black,delving_transfer}. More fundamentally, a fixed, deterministic classifier gives the same answer to the same input, so an example that fools it once will fool it every time.

\begin{table}[t]
\centering
\caption{How defenses answer a request. History denotes information retained from earlier queries. The last column describes a single request at deployment.}
\label{tab:intro-summary}
\small
\setlength{\tabcolsep}{4pt}
\begin{tabular}{@{}lcl@{}}
\toprule
Defense & History & Operation on the current request \\
\midrule
Blacklight~\citep{blacklight} & Yes & Match a fingerprint against previous queries. \\
QPA~\citep{qpa} & Yes & Update and analyze a query provenance graph. \\
\midrule
AAA~\citep{aaa} & No & Transform the classifier's scores. \\
RND / RFD~\citep{rnd,rfd} & No & Perturb the input or intermediate features. \\
IG-BNN~\citep{ig-bnn} & No & Average logits over a fixed set of particles. \\
Adv-BNN~\citep{adv-bnn} & No & Average predictions over posterior draws. \\
\textbf{\sysname} & No & Sample one variant from a learned distribution. \\
\bottomrule
\end{tabular}
\end{table}

What can the service do without remembering past queries? Randomized defenses perturb the input or the internal features, or sample the model's weights, so that the same input can receive different answers~\citep{rnd,rfd,adv-bnn}. An example that fools the service once is then no longer certain to fool it again. But an adaptive attacker can repeat each query and average out the randomness using Expectation over Transformation (EOT), a known weakness of defenses that rely on randomness alone~\citep{eot,obfuscated}. When the random draws make similar mistakes, an example that fools their average fools most of them, and it works reliably again. We instead exploit the attacker's need for a stable target. Our approach is \emph{model mutation}, in which the service independently samples a variant of the classifier for each request, and the variants are trained to share fewer vulnerabilities. This can disrupt an attack at both stages. During generation, query-based attacks use the effect of one edit to choose the next~\citep{nes,square,hsja,rays}. An edit that helps against one variant may hurt against another. Even after the attacker finds an adversarial example, whether by querying the service or by using a surrogate, it may still fail to fool the variant that handles the next request.

\paragraph{What survives averaging?} 
Model mutation is also random, so an attacker can apply EOT to it as well, estimating the mean scores or the expected attack loss~\citep{eot,obfuscated}. The service, however, still answers the next query with a single independently sampled variant, so what matters is whether the variants share the same mistakes. If every variant mistakes the perturbed dog for a cat, even large differences in their scores offer little protection.

Consider a classification margin that is positive for a correct prediction. At one perturbed input, every variant has margin $-1$. At another, half have margin $-3$ and half have margin $+1$. Both mean margins are $-1$, yet the first input fools every variant and the second fools only half. Even with perfect knowledge of the mean, an attacker seeking reliable evasion faces a \emph{transfer} problem: fooling the mean does not guarantee fooling the next variant. \emph{How can we train variants so that a perturbation found by averaging responses is less likely to fool the next variant?}

\paragraph{Learning which differences matter.}
We introduce \sysname, a stateless defense that learns model diversity by penalizing shared vulnerabilities. Consider two variants sampled during training. We craft a perturbation against the first and train the second to recover the correct label. We then reverse their roles. Simply rewarding different predictions could favor two variants that predict different wrong labels. Our objective instead rewards retaining the correct label. By penalizing transfer between sampled variants, we aim to limit transfer to a fresh variant from both the mean predictor and external surrogates. On the original image, we encourage their class probabilities to agree, so that benign users receive consistent answers.

Earlier methods train a fixed set of diverse models~\citep{dverge,trs,disjoint}. We instead learn a \emph{shared distribution} over low-rank adapters on a frozen backbone using Bayesian LoRA~\citep{lora,bayesian-lora,blob}. Each draw gives a new variant without further training. At inference, one variant answers the request in one forward pass, with no vote or comparison between predictions (\Cref{tab:intro-summary}).

\paragraph{From training to deployment.}
The service mutates online by sampling fresh adapter weights for every request. When latency matters, it can instead draw a pool of variants in advance and select one independently at random for each request, which, on CIFAR-10 with ResNet-50, cuts latency by about half and adds about $1$\,MB of storage per variant. The pool stores model parameters rather than past queries, so it never grows with traffic. Our main experiments use such a pool, and online sampling gives comparable robustness to query attacks.

\paragraph{Contributions.}
\begin{itemize}
\item We propose \sysname, a stateless defense that learns a shared distribution over low-rank adapters on a frozen backbone, rather than training a fixed set of models, and answers each query with one independent draw. Its training objective teaches each variant to stay correct on adversarial examples crafted against the others, so that the variants share fewer vulnerabilities. With the sampling rule and adapter placement held fixed, this objective substantially improves robustness under Square Attack with averaged responses~\citep{square,eot}, at some cost in clean accuracy (\Cref{tab:app_stage_full}).

\item We analyze how often an attack on the mean transfers to the next variant. For a linear model with random weights, we derive the probability of a correct response when the attacker knows the mean margin and its gradient exactly. At a fixed negative mean margin, a larger spread of margins across variants raises this probability. Given the measured mean and spread, the formula closely matches the fraction of trained variants that remain correct (\Cref{sec:method:analysis,sec:exp:theory}).

\item We evaluate \sysname on CIFAR-10 and ImageNet, where it achieves the highest robust accuracy in all twelve combinations of dataset, backbone, and standard query attack (\Cref{tab:main}). On CIFAR-10 with ResNet-50, when the attacker averages 30 responses per point under Square Attack~\citep{square}, it retains $59.5\%$ robust accuracy, compared with $23.1\%$ for the strongest randomized baseline, Adv-BNN~\citep{adv-bnn} (\Cref{tab:eot}). It also achieves the highest robust accuracy among the compared defenses in all six transfer settings (\Cref{tab:transfer}). Even against surrogates trained with our own method, it retains at least $37.8\%$ (\Cref{tab:adaptive_replica}).

\end{itemize}

\section{Related Work}
\label{sec:related}

\subsection{Query-based and transfer-based attacks}

Query-based attacks use returned prediction scores or labels to iteratively construct adversarial examples, including score-based attacks such as NES and Square and decision-based attacks such as HopSkipJump and RayS~\citep{zoo,nes,square,boundary,signflip,hsja,rays,psja}. Against randomized defenses, repeated querying can stabilize this feedback: EOT averages responses to optimize a mean or expected attack objective~\citep{obfuscated,eot}, while analogous repetition can stabilize hard-label decisions~\citep{hsja,psja}. Transfer-based attacks instead bypass target-query feedback altogether by crafting perturbations on surrogate models and submitting only the resulting adversarial examples~\citep{practical_black,delving_transfer}, commonly using gradient-based attacks and techniques that enhance surrogate-to-target transfer~\citep{pgd,mifgsm,difgsm,tifgsm}.

\subsection{Stateful and stateless query defenses}
Stateful defenses identify attacks from relationships among queries, including similarity to stored inputs~\citep{sd,blacklight}, query provenance~\citep{qpa}, and patterns in query updates~\citep{mind_the_gap}. They can detect an attack as it is being constructed, but require retaining and processing information across requests. Perturbations crafted offline and submitted without related target queries do not expose the construction sequence on which such detection relies~\citep{sd}. We focus on stateless defenses that seek robust predictions without retaining or relying on query history.

Stateless defenses reshape returned scores~\citep{aaa,dld,rls}, optimize inputs at inference~\citep{counter_samples}, or randomize inputs or intermediate features~\citep{snd}. Label-preserving score transformations leave the hard-label interface unchanged, while counter-sample optimization requires per-query gradients. RND and RFD randomize inputs~\citep{rnd} and intermediate features~\citep{rfd}, respectively, and can affect both scores and labels with a single forward pass. \sysname retains this inference setting while learning predictors that agree on clean inputs but disagree along adversarial directions, reducing the transferability on which mean-based attacks depend.

\subsection{Bayesian defenses}
Bayesian neural networks model parameter uncertainty through a posterior, but posterior uncertainty is not itself a robustness mechanism: posterior inference alone does not guarantee adversarial robustness~\citep{attacking_bayes,evasion_bayes,unifying_bayes}. Adversarially robust Bayesian methods therefore commonly combine posterior modeling with adversarial training or additional robustness objectives~\citep{sebr,adv-bnn,ig-bnn}. Among the baselines evaluated in this work, Adv-BNN and IG-BNN aggregate multiple posterior predictions at inference~\citep{adv-bnn,ig-bnn}. A broader literature studies diversity-promoting ensembles and randomized or certified prediction~\citep{adp,diversity_train,dverge,trs,certified,pixeldp}, many of which rely on aggregation or repeated model evaluations at inference. In contrast, \sysname answers each query with a single predictor sampled from a learned distribution, while its training explicitly suppresses cross-predictor adversarial transfer and preserves agreement on clean inputs.

\subsection{Model Switching and Diversity}
Another line of work varies which model answers. Randomized ensembles select one member at random at inference~\citep{arc,barre}. Among moving target defenses, MTDeep picks a network from a given set with a game-theoretic strategy~\citep{mtdeep}, and Morphence replaces its pool of retrained models once a query budget is reached~\citep{morphence,morphence2}. \citet{disjoint} jointly train a set of models so that adversarial examples transfer poorly between them. DivNet gives different installations of a speech recognition model different variants to limit attack reuse~\citep{divnet}. \sysname instead learns a distribution over low-rank updates to a frozen backbone, and trains it so that each draw stays correct on perturbations crafted against other draws. Each query is then answered by an independent draw, and new variants require no further training.

\section{Threat Model}
\label{sec:threat}
We adopt a standard method-aware black-box threat model commonly used in query-based defense evaluations, in which deployment-instance state, including the target base weights, trained adapter parameters, and any cached predictor pool, remains private.

\paragraph{System and defender.}
We consider a prediction service that returns either a vector of class scores (\emph{score-based}) or only the top-1 label (\emph{decision-based}). The defender learns a distribution of predictors through low-rank adapters to a frozen base network (\Cref{sec:method:construction}). The defense is \emph{stateless}: it retains no query history and independently selects one predictor for each request. A single forward pass through the selected predictor produces the response, without voting or averaging.

\paragraph{Adversary.}
The adversary is \emph{method-aware}: it knows the defense design and training procedure, but accesses the deployed model only through its prediction interface. The target's base weights, trained adapter parameters and any cached predictor pool remain private. Target-specific configuration choices, such as adapter placement and hyperparameters, are not assumed known, although the adversary may use published configurations or search over alternatives when training independent surrogates. It may choose queries adaptively and repeat evaluations at the same input to apply EOT. It may also craft perturbations offline using white-box surrogates, including independently trained instances of \sysname, without querying the target during construction. Offline computation is unrestricted. Its goal is \emph{untargeted evasion}: given a correctly classified input $x$, it seeks a perturbation $\delta$ to maximize the probability that $x+\delta$ is misclassified over the defense's randomness. Unless stated otherwise, $\|\delta\|_\infty \le \epsilon$ with $\epsilon=0.05$ in $[0,1]$ pixel space. For query-based attacks, the default nominal budgets are $10^4$ queries per input in the score-based setting and $2\times10^4$ in the decision-based setting. With $m$ EOT repetitions per point, the interface-query budget is $m$ times the nominal budget. Detailed attack settings, clean-input eligibility, and success criteria are specified in \Cref{sec:exp:setup}. 

\section{Method}
\label{sec:method}

\sysname learns a distribution $q_\phi$ over predictors $f_\psi$ that preserves agreement on clean
inputs while suppressing adversarial transfer across sampled predictors.
We first formulate this learning objective (\Cref{sec:method:training}), then instantiate the
distribution with stochastic low-rank adapters to a frozen base network
(\Cref{sec:method:construction}).
Finally, we analyze a stylized linear model in which the attacker knows the mean exactly
(\Cref{sec:method:analysis}).

\begin{figure}[t]
    \centering
    \includegraphics[width=0.95\linewidth]{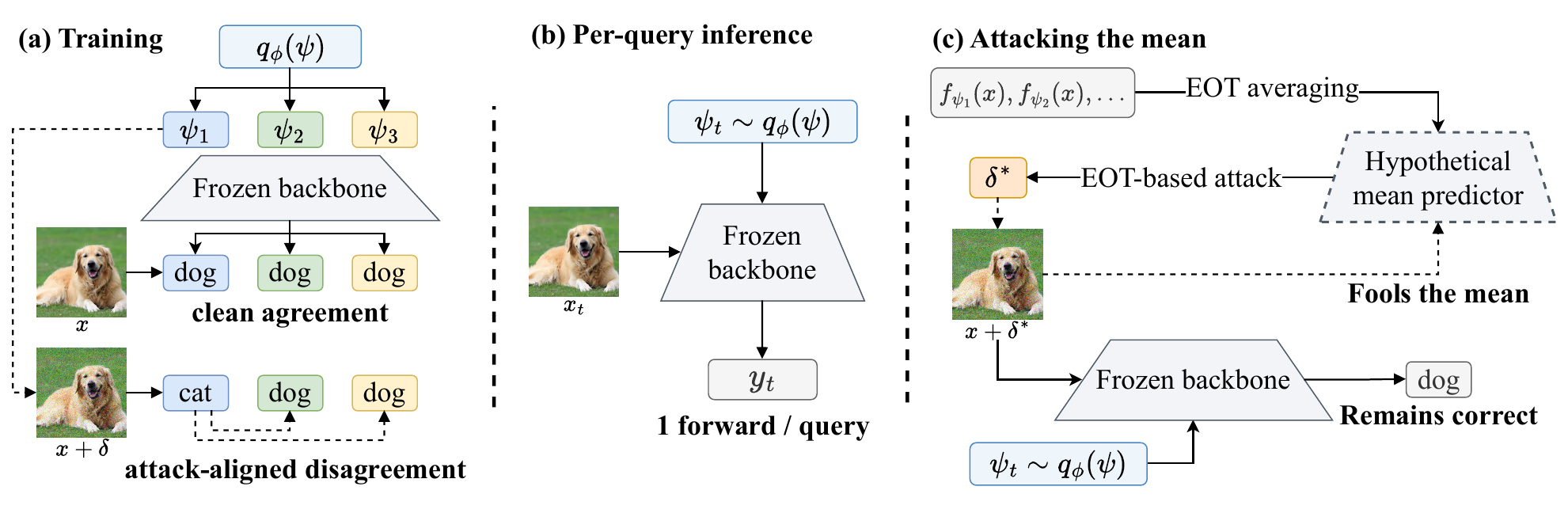}
    \caption{
        Overview of \sysname.
        \textbf{(a)} Training preserves clean agreement while penalizing adversarial failures that
        transfer across sampled predictors.
        \textbf{(b)} One randomly selected predictor answers each query in a single forward pass.
        \textbf{(c)} An EOT-based attack can fool the hypothetical mean response, yet a newly sampled predictor may remain correct.
    }
    \label{fig:overview}
    \aaf
\end{figure}

\subsection{Learning Against Cross-Predictor Transfer}
\label{sec:method:training}

Let $q_\phi$ be a trainable distribution over predictor-specific parameters $\psi$, with each
$\psi\sim q_\phi$ defining a predictor $f_\psi$, which we also call a model variant.
On clean inputs, sampled predictors should remain consistent; under attack, an adversarial example
optimized against one predictor should not reliably fool the others.
We learn $\phi$ by minimizing
\begin{equation}
\mathcal L(\phi)
=
\mathbb E_{\psi\sim q_\phi}\!\big[
\ell_{\mathrm{CE}}(f_\psi(x),y)
\big]
+\beta D_{\mathrm{KL}}\!\big(q_\phi\,\|\,p\big)
+\lambda_{\mathrm v}\mathcal V(x)
+\lambda_{\mathrm c}\mathcal C(x,y),
\label{eq:objective}
\end{equation}
averaged over training pairs $(x,y)$.
At each step, we draw $M$ independent predictors from $q_\phi$.
The cross-entropy term maintains clean accuracy and the KL term regularizes the learned
distribution toward $p$.

Let $\mathcal{Y}$ denote the set of class labels. The clean-consistency term
\begin{equation}
\mathcal V(x)
=
\frac{1}{|\mathcal Y|}
\sum_{k\in\mathcal Y}
\operatorname{Var}_{\psi\sim q_\phi}
\!\left[
\operatorname{softmax}_k(f_\psi(x))
\right]
\label{eq:clean-consistency}
\end{equation}
encourages agreement in predictive probabilities on clean inputs.

To suppress cross-predictor transfer, for each sampled predictor $f_{\psi_i}$ we construct an
adversarial perturbation $\delta_i$ and evaluate it on the remaining predictors:
\begin{equation}
\begin{aligned}
\mathcal C(x,y)=\frac{1}{M(M-1)}
\sum_{i\neq j}
\ell_{\mathrm{CE}}
\!\left(
f_{\psi_j}(x+\delta_i),y
\right),\quad 
\delta_i=\arg\max_{\|\delta\|_\infty\le\epsilon}
\ell_{\mathrm{CE}}
\!\left(
f_{\psi_i}(x+\delta),y
\right).
\end{aligned}
\label{eq:cross-model-consistency}
\end{equation}
We approximate the inner maximization with a few PGD steps.
Here $f_{\psi_i}$ acts as the attack source, while $f_{\psi_j}$ is trained to remain correct on the
resulting perturbation.
Thus $\mathcal C$ does not maximize predictor disagreement directly; instead, when a perturbation exposes a vulnerability of $f_{\psi_i}$, it discourages that vulnerability from being shared by the other sampled predictors.
Together with $\mathcal V$, which suppresses variation on clean inputs, this biases predictor differences toward attack-induced directions rather than benign inputs.
Empirically, the trained distribution exhibits this \emph{attack-aligned disagreement}, which we examine in \Cref{sec:exp:theory}. We use \emph{model diversity} for differences in which perturbations cause errors. We use \emph{disagreement} below for the spread of margins across variants at a given input. It is a diagnostic of the trained distribution, never a voting or detection rule.

\subsection{Stochastic Low-Rank Predictor Distribution}
\label{sec:method:construction}

The objective above only requires a trainable distribution of predictors.
We instantiate $q_\phi$ with stochastic low-rank adapters on a shared frozen base network.

Let $f_0$ be the frozen base classifier and $\mathcal A$ the adapted convolutional layers.
For each $\ell\in\mathcal A$, a low-rank adapter~\citep{lora} adds
$\Delta W_\ell=B_\ell A_\ell$, where
$B_\ell\in\mathbb R^{c^{\mathrm{out}}_\ell\times r}$,
$A_\ell\in\mathbb R^{r\times c^{\mathrm{in}}_\ell}$, and
$r\ll\min(c^{\mathrm{in}}_\ell,c^{\mathrm{out}}_\ell)$.
The adapter parameters
$\psi=\{(A_\ell,B_\ell)\}_{\ell\in\mathcal A}$ define a predictor $f_\psi$ that shares the frozen
base.

Following variational treatments of low-rank adapters~\citep{bayesian-lora,blob,bayesbackprop},
we parameterize $q_\phi(\psi)$ as a mean-field Gaussian with learned means and standard deviations
for $A_\ell$ and $B_\ell$, and use the Gaussian prior
$p(\psi)=\mathcal N(0,\sigma_p^2I)$.
Samples are obtained by reparameterization,
$A_\ell=\bar A_\ell+\sigma^A_\ell\odot\xi^A_\ell$ and
$B_\ell=\bar B_\ell+\sigma^B_\ell\odot\xi^B_\ell$,
with independent standard-Gaussian noise, making the objective in
\Cref{eq:objective} differentiable with respect to $\phi$.

\paragraph{Online mutation.}
For each request $x_t$, sample $\psi_t\sim q_\phi$ independently and evaluate $f_{\psi_t}(x_t)$ once. The sampled update applies only to that request. Subsequent mutations start from the same frozen weights, so changes never accumulate. The service needs no query log, client identity, or comparison with earlier outputs.

\paragraph{Caching variants.}
To avoid sampling weights on the critical path, draw $\psi_1,\ldots,\psi_K$ once at deployment and store their low-rank factors. For each request, sample one index uniformly with replacement. Conditional on the pool, the service samples from the empirical distribution on these $K$ draws. This approximation trades storage for latency. We use it in the main experiments and evaluate fresh draws separately (\Cref{tab:ablation_pool}).

\subsection{Mechanism Analysis with Exact Mean Access}
\label{sec:method:analysis}

To isolate the role of predictor disagreement after mean-estimation error has been removed, we
analyze a stylized linear margin model in which the attacker has exact access to the mean margin and
its gradient.

Let
\begin{equation}
s_\psi(x)=w^\top x+b,
\qquad
w=\bar w+\zeta,
\qquad
\mathbb E[\zeta]=0,\quad
\operatorname{Cov}(\zeta)=\Sigma,
\end{equation}
where a positive margin denotes a correct prediction.
The mean margin is
$\bar s(x)=\bar w^\top x+b$, and for a clean input $x_0$ let
$\bar\mu_0=\bar s(x_0)>0$.
An attacker that minimizes this mean margin within
$\|x-x_0\|_\infty\le\epsilon$ reaches
\begin{equation}
x^\star=x_0+\epsilon u,
\qquad
u=-\operatorname{sign}(\bar w),
\qquad
\bar s(x^\star)=\bar\mu_0-\epsilon\|\bar w\|_1.
\label{eq:mean-attacked-margin}
\end{equation}

\begin{proposition}[Single-query robustness]
\label{prop:single}
Under the linear model of \Cref{ass:linear}, assume that
$\zeta^\top x^\star$ is Gaussian (\Cref{ass:gauss}).
For $\sigma_\star>0$, the probability that a randomly selected predictor classifies
$x^\star$ correctly is
\begin{equation}
R(\epsilon)
=
\Phi\!\left(
\frac{\bar s(x^\star)}{\sigma_\star}
\right)
=
\Phi\!\left(
\frac{\bar\mu_0-\epsilon\|\bar w\|_1}
{\sqrt{x^{\star\top}\Sigma x^\star}}
\right),
\label{eq:single-query}
\end{equation}
where
$\sigma_\star^2=x^{\star\top}\Sigma x^\star$
is the variance of predictor margins at the attacked point.
The proof and zero-variance case are given in \Cref{app:single}.
\end{proposition}

Once the mean is fooled, $\bar s(x^\star)<0$, increasing $\sigma_\star$ at a fixed mean margin
raises $R(\epsilon)$ toward $1/2$.
Thus, in this model, disagreement reduces transfer from the attacked mean to a randomly sampled
predictor even though the attacker knows the mean and its gradient exactly.

For comparison, Gaussian input noise applied to a fixed linear predictor gives margin variance
$\rho^2\|w\|_2^2$, independent of the input (\Cref{lem:inputnoise}), whereas a predictor
distribution gives $x^\top\Sigma x$ and can therefore vary with the attack direction.
Under the additional covariance assumptions of \Cref{prop:ceiling,prop:replica}, the same model
further relates aligned disagreement to a positive per-query robustness floor and relates
surrogate-direction mismatch to reduced transfer.
These are conditional properties of the stylized model rather than general guarantees for the
nonlinear network.
We examine their empirical implications in \Cref{sec:exp:theory}.
\section{Evaluation}
\label{sec:exp}

We organize the evaluation around four questions: 
\textbf{Q1:} How does \sysname compare with existing defenses under standard score- and decision-based query attacks?
\textbf{Q2:} Does its robustness persist when repeated queries are used to average away stochastic feedback?
\textbf{Q3:} Does the advantage remain when the attacker bypasses target-query feedback entirely or knows the defense procedure?
\textbf{Q4:} Do empirical diagnostics support the learned-disagreement mechanism analyzed in \Cref{sec:method}?
After describing the common experimental setup (\Cref{sec:exp:setup}),
\Cref{sec:exp:main} addresses the first question,
\Cref{sec:exp:adaptive} addresses the next two, and \Cref{sec:exp:theory} examines the mechanism. \Cref{sec:limitations} discusses deployment and limitations.

\subsection{Experimental Setup}
\label{sec:exp:setup}

\paragraph{Models, defenses, and attacks.}
We evaluate on CIFAR-10 and ImageNet with ResNet-50 and WideResNet backbones, using CIFAR-10 with ResNet-50 for adaptive evaluations and diagnostics. The main results use pools of 50 variants for CIFAR-10 and 20 for ImageNet. We compare \sysname against RND~\citep{rnd}, RFD~\citep{rfd}, AAA~\citep{aaa}, IG-BNN~\citep{ig-bnn}, and Adv-BNN~\citep{adv-bnn}. A stateful detector such as QPA can reject requests, so its attack success rate depends on its detection threshold, false positives, and response policy~\citep{blacklight,qpa}. Comparing this with the accuracy of a classifier that must answer every request would conflate different outcomes. We therefore compare with defenses that, like ours, keep no query history. For DVERGE~\citep{dverge}, we use official ResNet-20 checkpoints because our retraining attempts were unstable. DVERGE targets transfer robustness rather than query defense; we compare its original ensemble (DVERGE-Ens) and a per-query random-member extension introduced here (DVERGE-Samp) under transfer attacks in \Cref{sec:exp:adaptive}. For DVERGE, reproduction details and supplementary NES-EOT and Square-EOT evaluations are provided in \Cref{sec:app:dverge}. Standard-query evaluations use NES and Square for score-based attacks and RayS for decision-based attacks; EOT and transfer adaptations are introduced in \Cref{sec:exp:adaptive}, with full configurations in \Cref{app:ours-impl-details,sec:app:baselines,sec:app:attacks}.

\paragraph{Evaluation protocol.}
We report conditional robust accuracy over inputs correctly classified by a single response of each defense. Following the majority-verification approach of RFD~\citep{rfd}, randomized defenses use repeated responses only to verify attack success and determine final outcomes, with nine responses in the standard-query evaluations. This evaluator-side check reduces premature stopping due to stochastic label flips and does not alter the deployed prediction rule: each query to \sysname is still answered by one sampled predictor in a single forward pass. Decision-based attacks separately use repeated queries to stabilize search feedback. \Cref{sec:app:attacks} gives the verification counts and other protocol details and reports the standard-query results with majority verification disabled throughout.

\begin{table}[t]
\caption{Clean and robust accuracy (\%) under standard black-box query attacks.}
\aaf
\label{tab:main}
\footnotesize
\begin{center}
\setlength{\tabcolsep}{4pt}
\begin{tabular}{llcccccccc}
\toprule
\multirow{2}{*}{\raisebox{-0.2em}{Architecture}} & \multirow{2}{*}{\raisebox{-0.2em}{Defense}} & \multicolumn{4}{c}{CIFAR-10} & \multicolumn{4}{c}{ImageNet} \\
\cmidrule(lr){3-6}\cmidrule(lr){7-10}
 &  & Clean & NES & Square & RayS & Clean & NES & Square & RayS \\
\midrule
\multirow{7}{*}{\shortstack[l]{WRN-28 / WRN-101}}
 & Undefended & 95.63 & 0.84 & 0.11 & 0.00 & 82.27 & 13.99 & 1.46 & 2.34 \\
 & RND & 92.76 & 38.03 & 61.43 & 66.84 & 80.59 & 57.87 & 71.50 & 75.74 \\
 & RFD & 94.72 & 31.58 & 61.68 & 63.16 & 81.60 & 77.41 & 78.39 & 80.12 \\
 & AAA & 95.63 & 63.27 & 57.89 & 17.99 & 82.35 & 81.52 & 82.00 & 54.39 \\
 & IG-BNN & 87.81 & 13.78 & 1.14 & 0.55 & 80.10 & 23.76 & 9.74 & 2.99 \\
 & Adv-BNN & 93.60 & 43.42 & 44.06 & 54.84 & 75.93 & 56.25 & 78.59 & 82.69  \\
 \cmidrule(lr){2-10}
 & \sysname & 91.44 & \textbf{64.47} & \textbf{70.15} & \textbf{87.91} & 83.98 & \textbf{83.19} & \textbf{85.29} & \textbf{85.80} \\
\midrule
\multirow{7}{*}{ResNet-50}
 & Undefended & 91.89 & 19.61 & 0.22 & 0.00 & 79.77 & 3.51 & 1.00 & 0.00 \\
 & RND & 87.22 & 67.78 & 18.46 & 58.62 & 79.30 & 50.19 & 64.03 & 72.12 \\
 & RFD & 90.60 & 72.78 & 39.08 & 59.78 & 78.41 & 70.74 & 70.49 & 77.44 \\
 & AAA & 91.28 & 72.77 & 37.47 & 9.29 & 80.23 & 81.26 & 63.10 & 43.56 \\
 & IG-BNN & 94.32 & 18.77 & 2.97 & 0.53 & 78.04 & 22.44 & 11.15 & 3.80 \\
 & Adv-BNN & 88.51 & 71.88 & 36.75 & 55.74 & 77.44 & 30.96 & 64.10 & 72.05 \\
  \cmidrule(lr){2-10}
 & \sysname & 88.71 & \textbf{73.37} & \textbf{64.57} & \textbf{76.14} & 78.35 & \textbf{87.02} & \textbf{79.82} & \textbf{84.18} \\
\bottomrule
\end{tabular}
\aaf
\end{center}
\end{table}

\subsection{Q1: Standard Query Attacks}
\label{sec:exp:main}

Across all four dataset--architecture configurations in \Cref{tab:main}, \sysname achieves the highest robust accuracy under NES, Square, and RayS, retaining at least 64.5\% on CIFAR-10 and 79.8\% on ImageNet. Some baselines remain competitive under individual attacks, but none matches this consistency across both score- and decision-based interfaces. These results establish robustness under standard attacks but do not determine whether the advantage survives once an attacker explicitly accounts for the defense's stochasticity; \textbf{Q2} tests through repeated-query attacks that stabilize the observed feedback (\Cref{sec:exp:adaptive}).

\subsection{Q2--Q3: Adaptive and Transfer Attacks}
\label{sec:exp:adaptive}

\textbf{Q2} averages away stochastic feedback through repeated querying, while \textbf{Q3} bypasses feedback from the deployed target altogether and further considers method-aware surrogates.

\begin{table}[t]
\centering

\begin{minipage}[t]{0.5\linewidth}
\vspace{0pt}
\centering

{\footnotesize
(a) NES-EOT\par
\begin{tabular}{lccc}
\toprule
Defense & $m{=}1$ & $m{=}10$ & $m{=}30$ \\
\midrule
RND & 68.4$_{\pm1.07}$ & 46.6$_{\pm0.98}$ & 41.5$_{\pm1.25}$ \\
RFD & 72.8$_{\pm0.30}$ & 50.2$_{\pm1.63}$ & 43.9$_{\pm1.21}$ \\
Adv-BNN & 71.9$_{\pm0.13}$ & 65.2$_{\pm0.89}$ & 57.1$_{\pm1.02}$ \\
\sysname & 73.7$_{\pm0.63}$ & 69.0$_{\pm0.97}$ & 67.8$_{\pm0.99}$ \\
\bottomrule
\end{tabular}\par}

\vspace{1.5em}

{\footnotesize
(b) Square-EOT\par
\begin{tabular}{lccc}
\toprule
Defense & $m{=}1$ & $m{=}10$ & $m{=}30$ \\
\midrule
RND & 18.5$_{\pm1.71}$ & 10.7$_{\pm0.78}$ & 10.1$_{\pm1.21}$ \\
RFD & 39.6$_{\pm1.07}$ & 29.1$_{\pm1.94}$ & 21.4$_{\pm1.52}$ \\
Adv-BNN & 36.8$_{\pm1.10}$ & 36.4$_{\pm0.77}$ & 23.1$_{\pm1.09}$ \\
\sysname & 62.8$_{\pm1.41}$ & 61.9$_{\pm0.64}$ & 59.5$_{\pm1.46}$ \\
\bottomrule
\end{tabular}\par}

\captionof{table}{Robust accuracy (\%) under EOT attacks with $m$ samples per query on CIFAR-10 and ResNet-50. Entries are mean$\pm$sample std over five runs with different seeds: the injected noise of RND and RFD; the pool draw or routing of Adv-BNN and \sysname.}
\label{tab:eot}
\end{minipage}
\hfill%
\begin{minipage}[t]{0.45\linewidth}
\vspace{0pt}
\centering

\includegraphics[width=\linewidth]{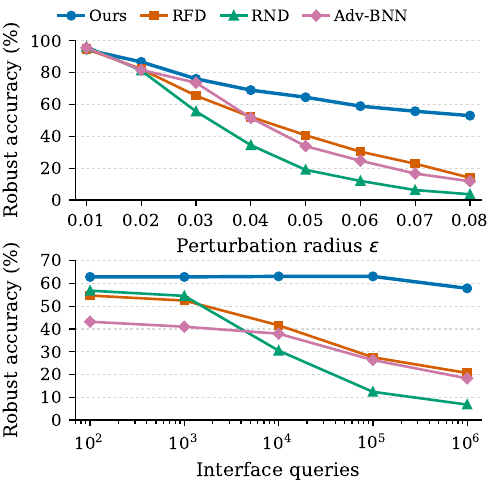}
\captionof{figure}{Robust accuracy under Square as the attacker raises the perturbation radius (top) and the total interface queries (bottom) on CIFAR-10 and ResNet-50.}
\label{fig:sweeps}
\end{minipage}
\end{table}

\paragraph{EOT-stabilized score feedback.}
\label{sec:exp:score_eot}
We evaluate both \emph{EOT-mean} with NES and \emph{EOT-loss} with Square~\citep{obfuscated,eot}, increasing the number of repeated responses per attack point from $m=1$ to $m=30$. As \Cref{tab:eot} shows, the randomized baselines degrade markedly as $m$ increases, whereas \sysname remains comparatively stable under both formulations. Thus, its robustness largely persists after stochastic score feedback is stabilized by repeated averaging.

\paragraph{Extended query and perturbation sweeps.}
We further stress the score-based evaluation to test whether the EOT results depend on the default query budget or perturbation radius. As \Cref{fig:sweeps} shows, \sysname degrades gradually as either increases, while the randomized baselines deteriorate much more sharply.

\paragraph{EOT-stabilized hard-label feedback.}
To test whether the EOT result extends to label-only interfaces, we evaluate $\ell_2$ HopSkipJump~\citep{hsja}\footnote{PopSkipJump~\citep{psja} did not converge reliably under our evaluation settings (ASR below $1\%$ for RND, RFD, and \sysname); we therefore report EOT-stabilized HopSkipJump.} with an EOT-majority oracle and report $\textsc{reach}@p$, the fraction of inputs driven to a single-query misclassification probability of at least $p$. Although the attack crosses the majority boundary on nearly all inputs, it reaches reliable misclassification much less often for \sysname: $\textsc{reach}@0.9$ is $14.4\%$, compared with $20.4$--$66.3\%$ for the other stochastic defenses (\Cref{tab:eot_hsja_main}). Thus, stabilizing hard-label feedback does not eliminate \sysname's advantage; full attack and distance results are given in \Cref{sec:app:eot_hsja_full}.

These results are also consistent with the exact-mean mechanism analysis in \Cref{sec:method:analysis}: even eliminating mean-response estimation error does not by itself guarantee that an adversarial example optimized against the mean will transfer reliably to the predictor sampled for a query.
 
\begin{table}[t]
\caption{Decision-based robustness under HSJA-EOT on CIFAR-10 and ResNet-50. $\textsc{reach}@p$ is the fraction of inputs the attack drives to a single-forward misclassification probability $\ge p$; \emph{lower is more robust}.}
\aaf
\label{tab:eot_hsja_main}
\footnotesize
\begin{center}
\begin{tabular}{lcccccc|c}
\toprule
& Undefended & RND & RFD & AAA & IG-BNN & Adv-BNN & \sysname \\
\midrule
$\textsc{reach}@{0.7}$ & 100.0 & 89.8 & 55.6 & 100.0 & 100.0 & 40.9 & 19.4 \\
$\textsc{reach}@{0.9}$ & 100.0 & 66.3 & 30.4 & 100.0 & 100.0 & 20.4 & 14.4 \\
\bottomrule
\end{tabular}
\end{center}
\aaf
\end{table}

\paragraph{Offline transfer without target feedback.}

\textbf{Q3} next removes target-query optimization altogether. If \sysname benefited mainly from making the deployed feedback difficult to optimize, an attacker that constructs perturbations entirely offline on surrogate models should bypass that advantage. We generate perturbations using $50$ steps of PGD, MI-FGSM, or MI-DI-TI on an independent AugMix-trained ResNeXt~\citep{resnext} (\emph{single}) or an equal-weight ensemble of four independent models with different architectures (\emph{ensemble}), and evaluate the resulting examples on the full CIFAR-10 test set. As \Cref{tab:transfer} shows, \sysname outperforms all evaluated baselines, including DVERGE-Ens and DVERGE-Samp, across all attacks and both surrogate settings. Under MI-DI-TI, it retains at least $70.4\%$ robust accuracy, exceeding the strongest baseline in each setting by $18.7$--$20.7$ percentage points. The advantage therefore persists when attack construction receives no feedback from the deployed target.

\begin{table*}[t]
\caption{Robust accuracy (\%) under transfer attacks on CIFAR-10. DVERGE uses ResNet-20, and the other targets use ResNet-50.}
\aaf
\label{tab:transfer}
\footnotesize
\begin{center}
\begin{tabular}{lcccccc}
\toprule
\multirow{2}{*}{\raisebox{-0.2em}{Defense}} & \multicolumn{3}{c}{Single} & \multicolumn{3}{c}{Ensemble} \\
\cmidrule(lr){2-4} \cmidrule(lr){5-7}
 & PGD & MI-FGSM & MI-DI-TI & PGD & MI-FGSM & MI-DI-TI \\
\midrule
RND & 23.94 & 19.16 & 19.22 & 25.67 & 15.83 & 11.59 \\
RFD & 21.47 & 17.58 & 16.79 & 21.71 & 13.02 & 10.29 \\
AAA & 22.08 & 18.57 & 17.68 & 22.93 & 13.72 & 10.66 \\
IG-BNN & 32.70 & 27.19 & 21.20 & 36.18 & 27.63 & 14.12 \\
Adv-BNN & 35.14 & 29.87 & 28.39 & 37.66 & 26.36 & 20.34 \\
DVERGE-Ens & 79.72 & 67.64 & 49.73 & 87.49 & 69.58 & 53.83 \\
DVERGE-Samp & 77.97 & 66.96 & 48.35 & 84.91 & 67.29 & 53.41 \\
\sysname & 85.84 & 82.50 & 70.40 & 88.36 & 84.72 & 72.55 \\
\bottomrule
\end{tabular}
\end{center}
\end{table*}

\paragraph{Method-aware surrogate transfer.}
Offline transfer still leaves open whether knowledge of the defense procedure enables stronger surrogates. We therefore train method-aware surrogates following the \sysname training procedure on independently trained base models, without access to the deployed base or trained adapters, varying the loss weights, adapter depth, or backbone in accordance with the black-box threat model of \Cref{sec:threat}. We attack these surrogates with PGD, MI-FGSM, and MI-DI-TI as above, using EOT with $m\in\{1,10\}$ to account for predictor randomness. \Cref{tab:adaptive_replica} summarizes the three surrogate groups, with full per-surrogate results in \Cref{tab:adaptive_replica_full}. Across all surrogate groups, attacks, and EOT settings, \sysname retains $37.8$--$63.7\%$ robust accuracy. These surrogates are stronger than the generic ones in \Cref{tab:transfer}. Even so, under each attack \sysname retains higher robust accuracy than RND, RFD, AAA, IG-BNN, and Adv-BNN do against the generic surrogates. Thus, under our threat model, knowledge of the training procedure alone does not eliminate the transfer gap.

\begin{table}[t]
\caption{Robust accuracy (\%) against method-aware surrogates on CIFAR-10 and ResNet-50. Mean over surrogates and EOT-$m$ settings; minimum in parentheses.}
\aaf
\label{tab:adaptive_replica}
\footnotesize
\begin{center}
\begin{tabular}{l@{\hspace{2em}}ccc}
\toprule
Surrogate & PGD & MI-FGSM & MI-DI-TI \\
\midrule
Different training loss weights & 54.86 (54.59) & 42.99 (42.76) & 42.29 (42.06) \\
Different adapter depth & 53.58 (52.87) & 42.97 (42.58) & 43.39 (42.37) \\
Different backbone & 59.28 (56.94) & 47.81 (46.06) & 40.65 (37.76) \\
\bottomrule
\end{tabular}
\end{center}
\end{table}

\subsection{Q4: Mechanism Diagnostics}
\label{sec:exp:theory}

\textbf{Q4} asks whether the trained predictor distribution exhibits the empirical signatures
suggested by the learning objective and the stylized analysis in \Cref{sec:method}.
We examine whether cross-vulnerability training yields EOT-persistent robustness, whether the
resulting predictor distribution exhibits attack-aligned disagreement, and whether directional
mismatch is associated with reduced transfer.
Additional linearization and assumption checks are provided in
\Cref{app:linearization,app:assumption-checks}.

\paragraph{Role of cross-vulnerability training.}
We first test whether robustness that survives EOT depends on the cross-vulnerability term
$\mathcal C$ rather than on predictor randomness alone.
Across the three full-depth adapter placements, $\lambda_{\mathrm c}=0$ yields substantial
robustness at $m=1$ but much larger degradation at $m=30$; EOT-surviving robustness emerges
consistently only once $\lambda_{\mathrm c}$ is sufficiently large (approximately $2$ in our sweep),
with a corresponding clean-accuracy trade-off.
The full ablation is reported in \Cref{app:exp:ablation}.

\begin{figure}[t]
\centering
\begin{minipage}[b]{0.46\linewidth}
  \centering
  \footnotesize
  \vspace{0.5em}
  \begin{tabular}{@{}lcccc@{}}
  \toprule
   & \multicolumn{2}{c}{$R$} & \multicolumn{2}{c}{Gradient var.} \\
  \cmidrule(lr){2-3}\cmidrule(lr){4-5}
  Defense & Pred. & Emp. & $u$ & clean \\
   &  &  &  & ($\times10^{-4}$) \\
  \midrule
  Undefended & 0.0898 & 0.0898 & 0.00 & 0.0 \\
  RND        & 0.0689 & 0.0688 & 3.60 & 105.0 \\
  RFD        & 0.0912 & 0.0914 & 5.27 & 1.5 \\
  \sysname{} & 0.3595 & 0.3599 & 5.52 & 3.9 \\
  \bottomrule
  \end{tabular}
 \captionof{table}{ Mechanism diagnostics on CIFAR-10 and ResNet-50. Pred.\ and Emp.\ $R$ are the input-averaged robustness predicted by \Cref{prop:single} and observed at $x^\star$, respectively. Gradient variance is measured along the attack direction $u$ and random clean directions.}
  \label{tab:mechanism}
\end{minipage}\hfill
\begin{minipage}[b]{0.50\linewidth}
  \centering
  \includegraphics[width=0.9\linewidth]{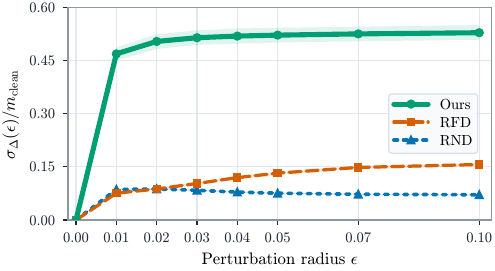}
 \captionof{figure}{Attack-induced disagreement versus perturbation radius on CIFAR-10 and ResNet-50: $\sigma_\Delta(\epsilon) =\operatorname{std}_\psi[\mu_\psi(x^\star(\epsilon))-\mu_\psi(x)]$, with $x^\star(\epsilon)=x+\epsilon u$, normalized by each defense's median clean margin.}
  \label{fig:sigma-growth}
\end{minipage}
\end{figure}

\paragraph{Calibration and attack-aligned disagreement.}
At each attacked input $x^\star$, substituting the measured mean and standard deviation of the predictor margins into \Cref{eq:single-query} yields a probability that agrees with the empirical fraction of correct predictors to within $4\times10^{-4}$ for every evaluated defense (\Cref{tab:mechanism}).
Because both use measurements at the same attacked points, this calibrates the Gaussian
moment-to-probability relation rather than independently predicting robust accuracy.
For \sysname, the margin-gradient variance along the attack direction exceeds that along random clean directions by more than four orders of magnitude, while \Cref{fig:sigma-growth} shows that attack-induced margin disagreement rises rapidly and remains near $0.53$, compared with $0.08$ for RND and $0.15$ for RFD.
Although RFD has comparable directional gradient variance, its finite-radius disagreement is much smaller, showing that local variance alone does not characterize the attack-induced structure associated with Proposition~2 and the cross-vulnerability objective in \Cref{sec:method:training}.

\paragraph{Directional mismatch and transfer.}
Finally, we use diagnostic probes with different cross-vulnerability weights, adapter depths, or backbones.
The loss-weight probes retain similar decision-direction alignment to the deployment, with angles of
$73.7^\circ$--$76.9^\circ$ and transfer rates of $0.49$--$0.55$.
Structural changes in adapter placement or backbone increase the decision-direction angle to approximately
$84^\circ$--$89^\circ$ and reduce transfer to $0.37$--$0.46$.
This separation across probe families supports the qualitative prediction of \Cref{prop:replica}:
greater directional mismatch between the surrogate and deployed predictor distribution suppresses
adversarial transfer.
Detailed results are provided in \Cref{app:probe-measurements}.

\subsection{Deployment and Limitations}
\label{sec:limitations}
On CIFAR-10 with ResNet-50, online mutation achieves $58.05\%$ conditional robust accuracy under Square-EOT at $m=30$, compared with $61.52\%$ for a 50-member pool in the same single-run comparison (\Cref{tab:ablation_pool}). The latter takes $3.96$\,ms per request, versus $8.36$\,ms for fresh draws and $2.50$\,ms for the base. Both implementations require a single forward pass. Sampling and applying the adapters still incur overhead.

Our results measure robustness under the stated query budgets and black-box access. An adversary that succeeds if \emph{any} retry returns an error has a different goal. If a fixed input has error probability $p$, independent resubmission $n$ times gives at least one error with probability $1-(1-p)^n$. We also do not establish robustness against an attacker with the deployed weights. The adaptive evaluations concentrate on CIFAR-10, and the advantage over other defenses can shrink on an adversarially trained backbone (\Cref{tab:at_base}).

\section{Conclusion}
\sysname learns which vulnerabilities to avoid sharing across model variants. A perturbation crafted against one draw becomes a training example for the others. This lets a service answer each request with one independently sampled variant, without tracking earlier queries. In our experiments, this training makes repeated averaging less effective at finding errors that persist across draws, and \sysname achieves the highest robust accuracy among the compared defenses on examples transferred from surrogate models. These gains come at some cost in clean accuracy and in the storage or latency needed to supply each variant. When a service keeps no query history, or an attack leaves none to inspect, learned model diversity can still offer protection.

\clearpage
\section*{Ethics Statement}

This work studies adversarial attacks and defenses for machine learning prediction interfaces. All attacks are conducted in controlled experimental settings on standard benchmark datasets and research models for the purpose of evaluating and improving adversarial robustness. The experiments do not involve human subjects, personal or sensitive data, or attacks on deployed third-party systems.

Adversarial attack techniques have inherent dual-use potential, as methods developed to evaluate defenses may also inform attempts to evade machine learning systems. However, the attacks considered in this work are established methods from the adversarial machine learning literature, and we use them to provide rigorous and reproducible evaluation of defensive mechanisms. We encourage the use of these techniques only for authorized research, evaluation, and testing of machine learning systems.

\section*{AI Use Statement}
Generative AI tools were used solely to assist with the writing and language polishing of this manuscript, including improving grammar, clarity, and phrasing. They were not used to formulate the research problem, develop the methodology or theoretical results, design experiments, implement the proposed method, analyze experimental results, or draw scientific conclusions. All AI-assisted text was reviewed and edited by the authors, who take full responsibility for the content of the manuscript.

\section*{Reproducibility Statement}

We have taken several steps to make our results reproducible. \Cref{app:theory} states every theoretical result with its assumptions and gives complete proofs, and \Cref{app:empirical-validation,app:assumption-checks} describe the measurements that test these results and assumptions on the trained defense. \Cref{app:ours-impl-details} identifies the base checkpoint, adapter placement, and training hyperparameters of every configuration (\Cref{tab:app-ours-hparams}); and \Cref{sec:app:attacks} specifies the attack settings, query budgets, EOT accounting, surrogate models, and evaluation protocol, including how attack success is judged. The EOT experiments report the mean and standard deviation over five runs that vary the attack and defense seeds. All datasets are publicly available. 

\bibliography{refs}

@inproceedings{qpa,
  title={Query provenance analysis: Efficient and robust defense against query-based black-box attacks},
  author={Li, Shaofei and Zhang, Ziqi and Jia, Haomin and Guo, Yao and Chen, Xiangqun and Li, Ding},
  booktitle={2025 IEEE Symposium on Security and Privacy (SP)},
  pages={1641--1656},
  year={2025},
  organization={IEEE}
}

@inproceedings{nes,
  title={Black-box adversarial attacks with limited queries and information},
  author={Ilyas, Andrew and Engstrom, Logan and Athalye, Anish and Lin, Jessy},
  booktitle={International conference on machine learning},
  pages={2137--2146},
  year={2018},
  organization={PMLR}
}

@inproceedings{square,
  title={Square attack: a query-efficient black-box adversarial attack via random search},
  author={Andriushchenko, Maksym and Croce, Francesco and Flammarion, Nicolas and Hein, Matthias},
  booktitle={European conference on computer vision},
  pages={484--501},
  year={2020},
  organization={Springer}
}

@inproceedings{hsja,
  title={Hopskipjumpattack: A query-efficient decision-based attack},
  author={Chen, Jianbo and Jordan, Michael I and Wainwright, Martin J},
  booktitle={2020 ieee symposium on security and privacy (sp)},
  pages={1277--1294},
  year={2020},
  organization={IEEE}
}

@inproceedings{eot,
  title={Synthesizing robust adversarial examples},
  author={Athalye, Anish and Engstrom, Logan and Ilyas, Andrew and Kwok, Kevin},
  booktitle={International conference on machine learning},
  pages={284--293},
  year={2018},
  organization={PMLR}
}

@inproceedings{obfuscated,
  title={Obfuscated gradients give a false sense of security: Circumventing defenses to adversarial examples},
  author={Athalye, Anish and Carlini, Nicholas and Wagner, David},
  booktitle={International conference on machine learning},
  pages={274--283},
  year={2018},
  organization={PMLR}
}

@inproceedings{rays,
  title={Rays: A ray searching method for hard-label adversarial attack},
  author={Chen, Jinghui and Gu, Quanquan},
  booktitle={Proceedings of the 26th ACM SIGKDD International Conference on Knowledge Discovery \& Data Mining},
  pages={1739--1747},
  year={2020}
}

@inproceedings{signflip,
  title={Boosting decision-based black-box adversarial attacks with random sign flip},
  author={Chen, Weilun and Zhang, Zhaoxiang and Hu, Xiaolin and Wu, Baoyuan},
  booktitle={European Conference on Computer Vision},
  pages={276--293},
  year={2020},
  organization={Springer}
}

@article{rnd,
  title={Random noise defense against query-based black-box attacks},
  author={Qin, Zeyu and Fan, Yanbo and Zha, Hongyuan and Wu, Baoyuan},
  journal={Advances in Neural Information Processing Systems},
  volume={34},
  pages={7650--7663},
  year={2021}
}

@inproceedings{rfd,
  title={Understanding the robustness of randomized feature defense against query-based adversarial attacks},
  author={Nguyen, Hung Quang and Lao, Yingjie and Pham, Tung and Wong, Kok-Seng and Doan, Khoa},
  booktitle={International Conference on Learning Representations},
  volume={2024},
  pages={54019--54039},
  year={2024}
}

@article{aaa,
  title={Adversarial attack on attackers: Post-process to mitigate black-box score-based query attacks},
  author={Chen, Sizhe and Huang, Zhehao and Tao, Qinghua and Wu, Yingwen and Xie, Cihang and Huang, Xiaolin},
  journal={Advances in Neural Information Processing Systems},
  volume={35},
  pages={14929--14943},
  year={2022}
}

@inproceedings{practical_black,
  title={Practical black-box attacks against machine learning},
  author={Papernot, Nicolas and McDaniel, Patrick and Goodfellow, Ian and Jha, Somesh and Celik, Z Berkay and Swami, Ananthram},
  booktitle={Proceedings of the 2017 ACM on Asia conference on computer and communications security},
  pages={506--519},
  year={2017}
}

@inproceedings{sebr,
  title={Robust bayesian neural networks by spectral expectation bound regularization},
  author={Zhang, Jiaru and Hua, Yang and Xue, Zhengui and Song, Tao and Zheng, Chengyu and Ma, Ruhui and Guan, Haibing},
  booktitle={Proceedings of the IEEE/CVF Conference on Computer Vision and Pattern Recognition},
  pages={3815--3824},
  year={2021}
}

@article{diversity_train,
  title={Improving adversarial robustness of ensembles with diversity training},
  author={Kariyappa, Sanjay and Qureshi, Moinuddin K},
  journal={arXiv preprint arXiv:1901.09981},
  year={2019}
}

@article{dverge,
  title={Dverge: diversifying vulnerabilities for enhanced robust generation of ensembles},
  author={Yang, Huanrui and Zhang, Jingyang and Dong, Hongliang and Inkawhich, Nathan and Gardner, Andrew and Touchet, Andrew and Wilkes, Wesley and Berry, Heath and Li, Hai},
  journal={Advances in Neural Information Processing Systems},
  volume={33},
  pages={5505--5515},
  year={2020}
}

@inproceedings{certified,
  title={Certified adversarial robustness via randomized smoothing},
  author={Cohen, Jeremy and Rosenfeld, Elan and Kolter, Zico},
  booktitle={international conference on machine learning},
  pages={1310--1320},
  year={2019},
  organization={PMLR}
}

@inproceedings{sd,
  title={Stateful detection of black-box adversarial attacks},
  author={Chen, Steven and Carlini, Nicholas and Wagner, David},
  booktitle={Proceedings of the 1st ACM Workshop on Security and Privacy on Artificial Intelligence},
  pages={30--39},
  year={2020}
}

@inproceedings{blacklight,
  title={Blacklight: Scalable defense for neural networks against query-based black-box attacks},
  author={Li, Huiying and Shan, Shawn and Wenger, Emily and Zhang, Jiayun and Zheng, Haitao and Zhao, Ben Y},
  booktitle={31st USENIX Security Symposium (USENIX Security 22)},
  pages={2117--2134},
  year={2022}
}

@inproceedings{bayesbackprop,
  title={Weight uncertainty in neural network},
  author={Blundell, Charles and Cornebise, Julien and Kavukcuoglu, Koray and Wierstra, Daan},
  booktitle={International conference on machine learning},
  pages={1613--1622},
  year={2015},
  organization={PMLR}
}

@inproceedings{mifgsm,
  title={Boosting adversarial attacks with momentum},
  author={Dong, Yinpeng and Liao, Fangzhou and Pang, Tianyu and Su, Hang and Zhu, Jun and Hu, Xiaolin and Li, Jianguo},
  booktitle={2018 IEEE/CVF Conference on Computer Vision and Pattern Recognition},
  pages={9185--9193},
  year={2018},
  organization={IEEE}
}

@inproceedings{difgsm,
  title={Improving transferability of adversarial examples with input diversity},
  author={Xie, Cihang and Zhang, Zhishuai and Zhou, Yuyin and Bai, Song and Wang, Jianyu and Ren, Zhou and Yuille, Alan L},
  booktitle={2019 IEEE/CVF conference on computer vision and pattern recognition (CVPR)},
  pages={2725--2734},
  year={2019},
  organization={IEEE}
}

@inproceedings{tifgsm,
  title={Evading defenses to transferable adversarial examples by translation-invariant attacks},
  author={Dong, Yinpeng and Pang, Tianyu and Su, Hang and Zhu, Jun},
  booktitle={2019 IEEE/CVF conference on computer vision and pattern recognition (CVPR)},
  pages={4307--4316},
  year={2019},
  organization={IEEE}
}

@inproceedings{psja,
  title={Popskipjump: Decision-based attack for probabilistic classifiers},
  author={Simon-Gabriel, Carl-Johann and Sheikh, Noman Ahmed and Krause, Andreas},
  booktitle={International Conference on Machine Learning},
  pages={9712--9721},
  year={2021},
  organization={PMLR}
}

@inproceedings{ig-bnn,
  title={Bayesian learning with information gain provably bounds risk for a robust adversarial defense},
  author={Doan, Bao Gia and Abbasnejad, Ehsan M and Shi, Javen Qinfeng and Ranasinghe, Damith C},
  booktitle={International Conference on Machine Learning},
  pages={5309--5323},
  year={2022},
  organization={PMLR}
}

@inproceedings{resnext,
  title={Aggregated residual transformations for deep neural networks},
  author={Xie, Saining and Girshick, Ross and Doll{\'a}r, Piotr and Tu, Zhuowen and He, Kaiming},
  booktitle={2017 IEEE conference on computer vision and pattern recognition (CVPR)},
  pages={5987--5995},
  year={2017},
  organization={IEEE}
}

@inproceedings{dld,
title={Dashed Line Defense: Plug-And-Play Defense Against Adaptive Score-Based Query Attacks},
author={Yanzhang Fu and Jizhou Luo and Zizheng Guo},
booktitle={The 29th International Conference on Artificial Intelligence and Statistics},
year={2026},
url={https://openreview.net/forum?id=lYqi9b9i6o}
}

@article{rls,
  title={Random logit scaling: Defending deep neural networks against black-box score-based adversarial example attacks},
  author={Dashtbani, Hamid and Dousti Gandomani, Mehdi and Sadeghzadeh, AmirMahdi},
  journal={Transactions on Machine Learning Research},
  year={2026},
  url={https://openreview.net/forum?id=CXafPv4aAG}
}

@inproceedings{mind_the_gap,
  title={Mind the gap: Detecting black-box adversarial attacks in the making through query update analysis},
  author={Park, Jeonghwan and McLaughlin, Niall and Alouani, Ihsen},
  booktitle={Proceedings of the IEEE/CVF Conference on Computer Vision and Pattern Recognition},
  pages={10235--10243},
  year={2025}
}

@article{counter_samples,
  title={Counter-samples: A stateless strategy to neutralize black-box adversarial attacks},
  author={Bokobza, Roey and Mirsky, Yisroel},
  journal={ACM Transactions on Intelligent Systems and Technology},
  volume={16},
  number={4},
  pages={1--23},
  year={2025},
  publisher={ACM}
}

@inproceedings{evasion_bayes,
  title={Evasion attacks against {B}ayesian predictive models},
  author={Arce, Pablo G and Naveiro, Roi and R{\'\i}os Insua, David},
  booktitle={Proceedings of the Forty-first Conference on Uncertainty in Artificial Intelligence},
  volume={286},
  pages={184--202},
  year={2025},
  organization={PMLR}
}

@article{unifying_bayes,
  title={A unifying {B}ayesian framework for adversarial robustness},
  author={Arce, Pablo G and Naveiro, Roi and R{\'\i}os Insua, David},
  journal={arXiv preprint arXiv:2510.09288},
  year={2025}
}

@article{attacking_bayes,
  title={Attacking bayes: On the adversarial robustness of bayesian neural networks},
  author={Feng, Yunzhen and Rudner, Tim GJ and Tsilivis, Nikolaos and Kempe, Julia},
  journal={Transactions on Machine Learning Research},
  year={2024},
  url={https://openreview.net/forum?id=C6wj17VBnu}
}

@inproceedings{adp,
  title={Improving adversarial robustness via promoting ensemble diversity},
  author={Pang, Tianyu and Xu, Kun and Du, Chao and Chen, Ning and Zhu, Jun},
  booktitle={International Conference on Machine Learning},
  pages={4970--4979},
  year={2019},
  organization={PMLR}
}

@inproceedings{trs,
  title={{TRS}: Transferability Reduced Ensemble via Promoting Gradient Diversity and Model Smoothness},
  author={Yang, Zhuolin and Li, Linyi and Xu, Xiaojun and Zuo, Shiliang and Chen, Qian and Zhou, Pan and Rubinstein, Benjamin I. and Zhang, Ce and Li, Bo},
  booktitle={Advances in Neural Information Processing Systems},
  volume={34},
  pages={17642--17655},
  year={2021},
  publisher={Curran Associates, Inc.}
}

@inproceedings{boundary,
  title={Decision-based adversarial attacks: Reliable attacks against black-box machine learning models},
  author={Brendel, Wieland and Rauber, Jonas and Bethge, Matthias},
  booktitle={International Conference on Learning Representations},
  year={2018}
}

@inproceedings{zoo,
  title={{ZOO}: Zeroth order optimization based black-box attacks to deep neural networks without training substitute models},
  author={Chen, Pin-Yu and Zhang, Huan and Sharma, Yash and Yi, Jinfeng and Hsieh, Cho-Jui},
  booktitle={Proceedings of the 10th ACM Workshop on Artificial Intelligence and Security},
  pages={15--26},
  year={2017}
}

@inproceedings{delving_transfer,
  title={Delving into transferable adversarial examples and black-box attacks},
  author={Liu, Yanpei and Chen, Xinyun and Liu, Chang and Song, Dawn},
  booktitle={International Conference on Learning Representations},
  year={2017}
}

@inproceedings{snd,
  title={On the effectiveness of small input noise for defending against query-based black-box attacks},
  author={Byun, Junyoung and Go, Hyojun and Kim, Changick},
  booktitle={Proceedings of the IEEE/CVF Winter Conference on Applications of Computer Vision},
  pages={3051--3060},
  year={2022}
}

@inproceedings{resnet,
  title={Deep residual learning for image recognition},
  author={He, Kaiming and Zhang, Xiangyu and Ren, Shaoqing and Sun, Jian},
  booktitle={Proceedings of the IEEE Conference on Computer Vision and Pattern Recognition},
  pages={770--778},
  year={2016}
}

@inproceedings{wrn,
  title={Wide residual networks},
  author={Zagoruyko, Sergey and Komodakis, Nikos},
  booktitle={British Machine Vision Conference},
  year={2016}
}

@inproceedings{vgg,
  title={Very deep convolutional networks for large-scale image recognition},
  author={Simonyan, Karen and Zisserman, Andrew},
  booktitle={International Conference on Learning Representations},
  year={2015}
}

@inproceedings{mobilenetv2,
  title={{MobileNetV2}: Inverted residuals and linear bottlenecks},
  author={Sandler, Mark and Howard, Andrew and Zhu, Menglong and Zhmoginov, Andrey and Chen, Liang-Chieh},
  booktitle={Proceedings of the IEEE Conference on Computer Vision and Pattern Recognition},
  pages={4510--4520},
  year={2018}
}

@inproceedings{augmix,
  title={{AugMix}: A simple data processing method to improve robustness and uncertainty},
  author={Hendrycks, Dan and Mu, Norman and Cubuk, Ekin D and Zoph, Barret and Gilmer, Justin and Lakshminarayanan, Balaji},
  booktitle={International Conference on Learning Representations},
  year={2020}
}

@inproceedings{imagenet,
  title={{ImageNet}: A large-scale hierarchical image database},
  author={Deng, Jia and Dong, Wei and Socher, Richard and Li, Li-Jia and Li, Kai and Fei-Fei, Li},
  booktitle={Proceedings of the IEEE Conference on Computer Vision and Pattern Recognition},
  pages={248--255},
  year={2009}
}

@inproceedings{adv-bnn,
  title={{Adv-BNN}: Improved adversarial defense through robust {B}ayesian neural network},
  author={Liu, Xuanqing and Li, Yao and Wu, Chongruo and Hsieh, Cho-Jui},
  booktitle={International Conference on Learning Representations},
  year={2019}
}

@inproceedings{pgd,
  title={Towards deep learning models resistant to adversarial attacks},
  author={Madry, Aleksander and Makelov, Aleksandar and Schmidt, Ludwig and Tsipras, Dimitris and Vladu, Adrian},
  booktitle={International Conference on Learning Representations},
  year={2018}
}

@inproceedings{pixeldp,
  title={Certified robustness to adversarial examples with differential privacy},
  author={Lecuyer, Mathias and Atlidakis, Vaggelis and Geambasu, Roxana and Hsu, Daniel and Jana, Suman},
  booktitle={2019 IEEE Symposium on Security and Privacy (SP)},
  pages={656--672},
  year={2019},
  organization={IEEE}
}

@inproceedings{lora,
  title={{LoRA}: Low-rank adaptation of large language models},
  author={Hu, Edward J and Shen, Yelong and Wallis, Phillip and Allen-Zhu, Zeyuan and Li, Yuanzhi and Wang, Shean and Wang, Lu and Chen, Weizhu},
  booktitle={International Conference on Learning Representations},
  year={2022}
}

@inproceedings{bayesian-lora,
  title={Bayesian low-rank adaptation for large language models},
  author={Yang, Adam and Robeyns, Maxime and Wang, Xi and Aitchison, Laurence},
  booktitle={international conference on learning representations},
  volume={2024},
  pages={1812--1842},
  year={2024}
}

@article{blob,
  title={Blob: Bayesian low-rank adaptation by backpropagation for large language models},
  author={Wang, Yibin and Shi, Haizhou and Han, Ligong and Metaxas, Dimitris and Wang, Hao},
  journal={Advances in neural information processing systems},
  volume={37},
  pages={67758--67794},
  year={2024}
}

@article{robustbench,
  title={Robustbench: a standardized adversarial robustness benchmark},
  author={Croce, Francesco and Andriushchenko, Maksym and Sehwag, Vikash and Debenedetti, Edoardo and Flammarion, Nicolas and Chiang, Mung and Mittal, Prateek and Hein, Matthias},
  journal={arXiv preprint arXiv:2010.09670},
  year={2020}
}

@article{dverge-hard1,
  title={Disrupting adversarial transferability in deep neural networks},
  author={Wiedeman, Christopher and Wang, Ge},
  journal={Patterns},
  volume={3},
  number={5},
  year={2022},
  publisher={Elsevier}
}

@inproceedings{dverge-hard2,
title={Saliency Diversified Deep Ensemble for Robustness to Adversaries},
author={Alex Bogun and Dimche Kostadinov and Damian Borth},
booktitle={The AAAI-22 Workshop on Adversarial Machine Learning and Beyond},
year={2022},
url={https://openreview.net/forum?id=wGkmGrDsco8}
}

@article{dverge-hard3,
  title={An adversarial transferability metric based on SVD of Jacobians to disentangle the correlation with robustness},
  author={Qin, Ruoxi and Wang, Linyuan and Du, Xuehui and Ma, Shuxiao and Chen, Xingyuan and Yan, Bin},
  journal={Applied Intelligence},
  volume={53},
  number={10},
  pages={11636--11653},
  year={2023},
  publisher={Springer}
}

@inproceedings{mtdeep,
  title={{MTDeep}: Boosting the security of deep neural nets against adversarial attacks with moving target defense},
  author={Sengupta, Sailik and Chakraborti, Tathagata and Kambhampati, Subbarao},
  booktitle={Decision and Game Theory for Security (GameSec)},
  pages={479--491},
  year={2019},
  organization={Springer}
}

@inproceedings{morphence,
  title={{Morphence}: Moving target defense against adversarial examples},
  author={Amich, Abderrahmen and Eshete, Birhanu},
  booktitle={Annual Computer Security Applications Conference (ACSAC)},
  pages={61--75},
  year={2021}
}

@article{morphence2,
  title={{Morphence-2.0}: Evasion-resilient moving target defense powered by out-of-distribution detection},
  author={Amich, Abderrahmen and Kaboudi, Ata and Eshete, Birhanu},
  journal={arXiv preprint arXiv:2206.07321},
  year={2022}
}

@inproceedings{disjoint,
  title={What's in the box?! {D}eflecting adversarial attacks by randomly deploying adversarially-disjoint models},
  author={Abdelnabi, Sahar and Fritz, Mario},
  booktitle={Proceedings of the 8th ACM Workshop on Moving Target Defense},
  pages={3--12},
  year={2021}
}

@inproceedings{arc,
  title={Adversarial vulnerability of randomized ensembles},
  author={Dbouk, Hassan and Shanbhag, Naresh},
  booktitle={International Conference on Machine Learning},
  pages={4890--4917},
  year={2022},
  organization={PMLR}
}

@inproceedings{barre,
  title={On the robustness of randomized ensembles to adversarial perturbations},
  author={Dbouk, Hassan and Shanbhag, Naresh},
  booktitle={International Conference on Machine Learning},
  pages={7303--7328},
  year={2023},
  organization={PMLR}
}

@inproceedings{divnet,
  title={Diversified neural networks: Defeating adversarial attacks via numerous orthogonal variants},
  author={Meng, Ying and Zeng, Qiang},
  booktitle={Proceedings of the 24th Annual International Conference on Mobile Systems, Applications and Services (MobiSys)},
  pages={448--463},
  year={2026}
}
\bibliographystyle{iclr2027_conference}

\clearpage
\appendix

\section{Theoretical Analysis and Empirical Validation}
\label{app:theory}
This appendix states the analysis of \Cref{sec:method:analysis} in full and tests it on the trained defense. Every result answers one question: \textbf{when an example is crafted against a fixed function, how likely is it to fool the predictor that answers the query? }\Cref{app:assumptions} fixes the model and assumptions. \Cref{app:single,app:inputnoise,app:alignment} take the fixed function to be the mean response: single-query robustness, the contrast with input randomization, and the floor under aligned disagreement. \Cref{app:transfer} takes it to be a surrogate or a differentiable proxy. \Cref{app:linearization} connects the linear model to the trained network, \Cref{app:empirical-validation} tests each result on it, and \Cref{app:assumption-checks} checks the modeling approximations.

\subsection{Setup and Assumptions}
\label{app:assumptions}

This section fixes the model, the attack, and the assumptions shared by all results that follow; each later result states only the conditions specific to it. We use the notation of \Cref{sec:method:analysis} and the perturbation set of the main text, the $\ell_\infty$ ball $\{x:\|x-x_0\|_\infty\le\epsilon\}$ around a correctly classified input $x_0$. The only exception is \Cref{app:transfer}, which works in $\ell_2$ for the reason given there.

\begin{assumption}[Linear model]\label{ass:linear}
Each predictor $\psi$ has margin $s_\psi(x)=w^\top x+b$, where $w=\bar w+\zeta$ with $\mathbb E[\zeta]=0$ and $\operatorname{Cov}(\zeta)=\Sigma\succeq0$, and the bias $b$ is fixed. A positive margin denotes a correct prediction. The mean response is $\bar s(x)=\bar w^\top x+b$, with clean margin $\bar\mu_0=\bar s(x_0)>0$.
\end{assumption}

Real predictors are nonlinear. \Cref{app:linearization} maps each quantity of \Cref{ass:linear} to a gradient statistic of the trained network, and \Cref{app:assumption-checks} checks the local linearity on which this mapping relies.

\paragraph{Attack against the mean.} We grant the adversary exact access to the mean response $\bar s$ and its gradient, which EOT can only estimate from repeated queries \citep{eot}. Because $\bar s$ is linear, its minimizer within the perturbation set moves every coordinate against the sign of $\bar w$:
\begin{equation}\label{eq:mean-attack}
x^\star=\arg\min_{\|x-x_0\|_\infty\le\epsilon}\bar s(x)=x_0+\epsilon u,\qquad \bar s(x^\star)=\bar\mu_0-\epsilon\|\bar w\|_1,
\end{equation}
where $u=-\operatorname{sign}(\bar w)$ is the attack direction. We call this attacker the mean-gradient adversary; it is what a mean-based EOT attack approaches as its estimate of the mean becomes exact. The mean is fooled once $\epsilon$ exceeds $\epsilon_0=\bar\mu_0/\|\bar w\|_1$. Holding the exact gradient that gradient masking would hide, this adversary rules out masking as the source of any robustness derived below \citep{obfuscated}.

\paragraph{Robustness measure.} Each query at $x^\star$ is still answered by one randomly selected predictor. The quantity of interest is the single-query robustness $R(\epsilon)=\Pr_\psi[s_\psi(x^\star)>0]$, the probability that the selected predictor classifies $x^\star$ correctly. Equivalently, $1-R(\epsilon)$ is the probability that the adversarial example crafted against the mean transfers to that predictor. Probabilities are over the selection of the predictor, either from the learned distribution or uniformly from the deployed pool. \Cref{app:transfer} evaluates the same quantity when the example is crafted on a surrogate instead of the mean.

\begin{assumption}[Gaussian projection]\label{ass:gauss}
At every attack point $x$ considered, the projection $\zeta^\top x$ is Gaussian.
\end{assumption}

This holds exactly when $\zeta$ is Gaussian. \Cref{app:assumption-checks} checks it on the deployed pool, where $\zeta^\top x^\star$ is observed directly as the deviation of each predictor's margin from the mean margin.

\subsection{Single-Query Robustness}
\label{app:single}

We first ask how likely the adversarial example crafted against the mean is to fool the predictor that answers the query. \Cref{prop:single} answers this in closed form.

\begin{proposition*}[Single-query robustness; \Cref{prop:single} restated]
Under \Cref{ass:linear,ass:gauss}, let $x^\star$ be the point in \eqref{eq:mean-attack}, and suppose $\sigma_\star>0$. The probability that a randomly selected predictor classifies $x^\star$ correctly is
\begin{equation}
R(\epsilon)=\Phi\!\left(\frac{\bar s(x^\star)}{\sigma_\star}\right)=\Phi\!\left(\frac{\bar\mu_0-\epsilon\|\bar w\|_1}{\sqrt{x^{\star\top}\Sigma x^\star}}\right),
\end{equation}

where $\Phi$ is the standard normal CDF and $\sigma_\star^2=x^{\star\top}\Sigma x^\star$ measures margin disagreement across predictors at $x^\star$.
\end{proposition*}

\begin{proof}
Since $w=\bar w+\zeta$ and $b$ is fixed, a randomly selected predictor has margin $s_\psi(x^\star)=\bar s(x^\star)+\zeta^\top x^\star$ at the attacked point, where $\zeta^\top x^\star$ has mean zero and variance $x^{\star\top}\Sigma x^\star=\sigma_\star^2$. Therefore
\begin{equation}
R(\epsilon)=\Pr\big[\zeta^\top x^\star>-\bar s(x^\star)\big]=1-\Phi\!\left(-\frac{\bar s(x^\star)}{\sigma_\star}\right)=\Phi\!\left(\frac{\bar s(x^\star)}{\sigma_\star}\right),
\end{equation}

where the second equality uses \Cref{ass:gauss}. Substituting $\bar s(x^\star)$ from \eqref{eq:mean-attack} gives the second form. If $\sigma_\star=0$, then $\zeta^\top x^\star=0$ almost surely, every predictor returns the mean margin, and $R(\epsilon)=\mathbb 1[\bar s(x^\star)>0]$.
\end{proof}

The zero-variance case corresponds to a deterministic model: the adversarial example crafted against the mean transfers with certainty once $\epsilon>\epsilon_0$. With disagreement, robustness depends on two quantities. The adversary controls the numerator $\bar s(x^\star)$, which turns negative beyond $\epsilon_0$; it does not target the denominator $\sigma_\star$, the disagreement at the point it reaches. Once the mean is fooled, $R(\epsilon)<1/2$ and, at a fixed mean margin, $R$ increases with $\sigma_\star$: disagreement at $x^\star$ is what keeps the example from transferring. \Cref{app:single-query-diagnostics} tests this prediction on the deployed pool, both in aggregate and input by input.

Where the mean is still correct, the same disagreement pulls $R$ toward $1/2$ from above and costs single-query accuracy. Disagreement is therefore useful only if it is low on clean inputs and high along adversarial directions, the split that the clean-consistency term $\mathcal V$ and the cross-vulnerability term $\mathcal C$ of the training objective are designed to produce. How $\sigma_\star$ evolves as the attack proceeds then determines robustness at larger radii: input noise contributes a variance that does not grow with the attack (\Cref{app:inputnoise}), whereas disagreement aligned with the decision direction grows with it and keeps $R$ above a positive floor (\Cref{app:alignment}).

\subsection{Comparison with Input Randomization}
\label{app:inputnoise}

\Cref{sec:method:analysis} contrasts learned disagreement with input randomization. This section derives the input-noise counterpart of \Cref{prop:single} in the setting of \Cref{app:assumptions}.

An input-noise defense evaluates a single fixed classifier with margin $s(x)=w^\top x+b$ at $x+n$, where $n\sim\mathcal N(0,\rho^2I)$ is drawn afresh for each query and $s(x_0)=\mu_0>0$. Its mean response is $\mathbb E_n[s(x+n)]=s(x)$, the classifier itself, so the mean-gradient adversary attacks $s$ directly and reaches $x^\star=x_0-\epsilon\operatorname{sign}(w)$ with $s(x^\star)=\mu_0-\epsilon\|w\|_1$. The margin returned at $x^\star$ is $s(x^\star)+w^\top n$, where $w^\top n\sim\mathcal N(0,\rho^2\|w\|_2^2)$.

\begin{lemma}[Input-noise robustness]\label{lem:inputnoise}
A single query at $x^\star$ is classified correctly with probability
\begin{equation}
R_{\mathrm{inp}}(\epsilon)=\Phi\!\left(\frac{\mu_0-\epsilon\|w\|_1}{\rho\|w\|_2}\right).
\end{equation}
\end{lemma}
\begin{proof}
The argument of \Cref{prop:single} applies with $\zeta^\top x^\star$ replaced by $w^\top n$, which is exactly Gaussian with variance $\rho^2\|w\|_2^2$.
\end{proof}

\Cref{prop:single,lem:inputnoise} share their form and differ only in the denominator. Input noise contributes $\rho^2\|w\|_2^2$, the same at every input and every radius, whereas a distribution of predictors contributes $x^{\star\top}\Sigma x^\star$, which depends on where the attack moves. Two consequences follow. First, input noise admits no floor: $R_{\mathrm{inp}}$ decreases to zero as $\epsilon$ grows, and reaching $R_{\mathrm{inp}}\le\alpha<1/2$ takes only a fixed extra radius beyond the radius $\mu_0/\|w\|_1$ at which the classifier is fooled:
\begin{equation}\label{eq:proof:eps}
\epsilon\ \ge\ \frac{\mu_0}{\|w\|_1}+|\Phi^{-1}(\alpha)|\,\frac{\rho\|w\|_2}{\|w\|_1}.
\end{equation}
Second, the only way to lengthen this extra radius is to raise $\rho\|w\|_2$, which lowers single-query accuracy on clean inputs, $\Phi(\mu_0/(\rho\|w\|_2))$, through the same quantity: the variance is paid on clean and attacked inputs alike. A distribution of predictors can instead concentrate its disagreement along the attack direction and keep it low on clean inputs (\Cref{app:alignment}). What matters is therefore not where the randomness is injected but whether the resulting disagreement depends on the input and its direction (\Cref{lem:inputnoise}).

\subsection{Robustness under Aligned Disagreement}
\label{app:alignment}

\Cref{prop:single} leaves open how $\sigma_\star$ behaves as the attack proceeds. Input noise keeps it fixed, so robustness vanishes beyond a fixed extra radius (\Cref{app:inputnoise}). This section identifies the covariance under which disagreement keeps pace with the attack and single-query robustness stays above a positive floor. For an arbitrary input $x$ we write $R(x)=\Pr_\psi[s_\psi(x)>0]$ and $\sigma(x)^2=x^\top\Sigma x$, so that $R(\epsilon)=R(x^\star)$ and $\sigma_\star=\sigma(x^\star)$, and we denote the decision direction by $\hat w=\bar w/\|\bar w\|_2$.

\begin{proposition}[Robustness floor under aligned disagreement]\label{prop:ceiling}
Under \Cref{ass:linear,ass:gauss}, suppose that $b>0$ and that $\Sigma\succeq\tau^2\hat w\hat w^\top$ for some $\tau>0$. Then, at every input $x$, a randomly selected predictor is correct with probability
\begin{equation}\label{eq:floor}
R(x)>\Phi\!\big(-\|\bar w\|_2/\tau\big).
\end{equation}
If $\Sigma=\tau^2\hat w\hat w^\top$, the bound is tight: along the mean-gradient attack, $R(\epsilon)$ decreases from $1/2$ at $\epsilon_0$ toward $\Phi(-\|\bar w\|_2/\tau)$ as $\epsilon\to\infty$.
\end{proposition}

\begin{proof}
Write $a=\hat w^\top x$, so that $\bar s(x)=\|\bar w\|_2\,a+b$ and, since $\Sigma\succeq\tau^2\hat w\hat w^\top$, $\sigma(x)\ge\tau|a|$. Applied at $x$ instead of $x^\star$, the argument of \Cref{prop:single} gives $R(x)=\Phi(\bar s(x)/\sigma(x))$ whenever $\sigma(x)>0$.

If $\bar s(x)\ge0$, then $R(x)\ge1/2>\Phi(-\|\bar w\|_2/\tau)$: either $\sigma(x)>0$ and $\Phi(\bar s(x)/\sigma(x))\ge1/2$, or $\sigma(x)=0$, which forces $a=0$ and hence $\bar s(x)=b>0$, so every predictor is correct.

If $\bar s(x)<0$, then $a<-b/\|\bar w\|_2<0$ and $\sigma(x)\ge\tau|a|>0$. Dividing the negative margin $\bar s(x)$ by the larger quantity $\sigma(x)$ can only raise the ratio, so
\[
\frac{\bar s(x)}{\sigma(x)}\ \ge\ \frac{\|\bar w\|_2\,a+b}{\tau|a|}\ =\ -\frac{\|\bar w\|_2}{\tau}+\frac{b}{\tau|a|}\ >\ -\frac{\|\bar w\|_2}{\tau},
\]
which gives \eqref{eq:floor}.

If $\Sigma=\tau^2\hat w\hat w^\top$, the first inequality holds with equality. Along the mean-gradient attack, $a=\hat w^\top x^\star=\hat w^\top x_0-\epsilon\|\bar w\|_1/\|\bar w\|_2$ decreases linearly in $\epsilon$ and equals $-b/\|\bar w\|_2$ at $\epsilon_0$, where $R=1/2$. Beyond $\epsilon_0$, $|a|$ grows without bound, so $R(\epsilon)=\Phi\big(-\|\bar w\|_2/\tau+b/(\tau|a|)\big)$ decreases toward $\Phi(-\|\bar w\|_2/\tau)$.
\end{proof}

Both conditions have a direct reading. At $x=0$ the random part $\zeta^\top x$ vanishes and all predictors return the same margin $b$; taking this reference point to be the clean input $x_0$, on which the predictors are trained to agree, gives $b=\bar\mu_0>0$. The condition $\Sigma\succeq\tau^2\hat w\hat w^\top$ requires every direction to carry disagreement at least $\tau$ times its component along $\hat w$, the only component of a perturbation that moves the mean. Together they make disagreement grow with the attack: pushing the mean below zero requires moving along $\hat w$, and $\sigma(x)\ge\tau|\hat w^\top x|$ grows with that movement, so wherever the mean is fooled, $\sigma(x)$ exceeds the fixed fraction $\tau/\|\bar w\|_2$ of $|\bar s(x)|$. In the linear model, a larger radius therefore deepens the mean margin without driving $R$ toward zero, whereas input noise loses all robustness beyond a fixed extra radius (\Cref{lem:inputnoise}).

Because the bound holds at every input, it does not depend on how the adversary reaches its final point.

\begin{corollary}[Floor against every adversary]\label{cor:anti-masking}
Under the conditions of \Cref{prop:ceiling}, no adversary can reduce single-query robustness below $\Phi(-\|\bar w\|_2/\tau)$, whatever objective it optimizes and whatever its access to the mean response and its gradient. In particular, the mean-gradient adversary of \eqref{eq:mean-attack}, which holds both exactly, satisfies $R(\epsilon)>\Phi(-\|\bar w\|_2/\tau)$ for every $\epsilon$.
\end{corollary}
\begin{proof}
Every attack ends at some input, and \Cref{prop:ceiling} bounds $R$ at every input.
\end{proof}

\begin{remark}[Robustness is not gradient masking]\label{rem:not-masking}
Gradient masking defends by denying the adversary a usable gradient \citep{obfuscated}. \Cref{cor:anti-masking} holds with the exact gradient in the adversary's hands, so the floor cannot come from masked or obfuscated gradients; it comes from disagreement along the direction the attack must traverse. The floor is also consistent with the standard test for stochastic gradients: robustness that stems from randomized gradients disappears once the adversary averages enough responses at the same point \citep{obfuscated,eot}, whereas here the averaged response is granted exactly and $R$ still stays above the floor.
\end{remark}

The floor depends on $\Sigma$ only through $\tau$, so disagreement outside the decision direction does not raise it. Where the mean is fooled, such disagreement can only increase $R$; where the mean is correct, including on clean inputs, it lowers $R$ toward $1/2$ (\Cref{app:single}). Isotropic disagreement $\Sigma=s_\perp^2I$ illustrates the trade: it satisfies \Cref{prop:ceiling} with $\tau=s_\perp$, but spends the same variance on every direction. Since the average variance along a random direction is $\operatorname{tr}(\Sigma)/d$ for any $\Sigma$, where $d$ is the input dimension, a fixed amount of disagreement along random directions allows $\tau^2$ to range from that amount, for isotropic $\Sigma$, up to $d$ times it, for $\Sigma$ concentrated on $\hat w$. The comparison in \Cref{sec:exp:theory} between gradient variance along the attack direction and along random directions is the empirical counterpart of this concentration.

The floor is a statement about the linear model and bounds per-query robustness; at any finite radius $R$ lies strictly above it. Real predictors are linear only locally (\Cref{app:linearization,app:assumption-checks}), so the floor describes perturbations within that regime rather than arbitrarily large ones, which can turn the input into a natural image of another class on which all predictors agree. Its empirical counterparts are per-query measurements: the single-query robustness of the deployed pool at the attacked point (\Cref{sec:exp:theory}), and the hard-label attack of \Cref{tab:eot_hsja_full}, which is not constrained in radius and, as expected of such an attack, crosses the majority boundary on nearly all inputs, yet drives far fewer of them to a misclassification probability of $0.9$.

\subsection{Surrogate Transfer under Directional Mismatch}
\label{app:transfer}

\Cref{prop:single} concerns an example crafted against our mean. A transfer adversary instead crafts its example against a surrogate it has built and submits it to the deployed defense. Under the conditions of \Cref{prop:ceiling}, \Cref{cor:anti-masking} already bounds its success by one minus the floor; this section shows how transfer depends on the direction the surrogate chooses. We work in $\ell_2$ here, where a surrogate's attack direction coincides with its decision direction, so that the angle between decision directions, the quantity measured in \Cref{app:probe-measurements}, is what enters the analysis; for an $\ell_\infty$ attack the same statements hold with $\theta$ the angle between $\hat w$ and the perturbation direction and $\epsilon$ the $\ell_2$ length of the perturbation. As in the reading of \Cref{prop:ceiling}, we place the reference point of the linear model at the clean input, $x_0=0$, so that $b=\bar\mu_0$ and disagreement is measured from the clean input.

A surrogate with unit decision direction $\hat w_{\mathrm{sur}}$ attacks along it, reaching $x^\star=-\epsilon\hat w_{\mathrm{sur}}$. Its alignment with our decision direction is $\cos\theta=\hat w^\top\hat w_{\mathrm{sur}}$, and its example transfers when the selected predictor misclassifies it, that is, when $\bar s(x^\star)+\zeta^\top x^\star<0$.

\begin{lemma}[General transfer]\label{lem:transfer}
Under \Cref{ass:linear,ass:gauss}, the example transfers to a randomly selected predictor with probability
\[
P_{\mathrm{trans}}(\epsilon)=\Phi\!\left(\frac{\epsilon\|\bar w\|_2\cos\theta-\bar\mu_0}{\epsilon\sqrt{\hat w_{\mathrm{sur}}^\top\Sigma\,\hat w_{\mathrm{sur}}}}\right).
\]
\end{lemma}
\begin{proof}
At $x^\star=-\epsilon\hat w_{\mathrm{sur}}$ the mean margin is $\bar s(x^\star)=\bar\mu_0-\epsilon\|\bar w\|_2\cos\theta$ and the disagreement is $\sigma(x^\star)=\epsilon\sqrt{\hat w_{\mathrm{sur}}^\top\Sigma\hat w_{\mathrm{sur}}}$. The argument of \Cref{prop:single} gives $P_{\mathrm{trans}}=\Pr[\zeta^\top x^\star<-\bar s(x^\star)]=\Phi(-\bar s(x^\star)/\sigma(x^\star))$.
\end{proof}

Transfer is governed by two quantities. The numerator carries the alignment: only the component of the perturbation along $\hat w$ moves the mean, so a surrogate at angle $\theta$ needs radius $\epsilon/\cos\theta$ to move it as far as an aligned attack of radius $\epsilon$. The denominator is our disagreement along the direction the surrogate chose, which the surrogate does not control. At $\theta=0$ the surrogate attacks along our own decision direction, and \Cref{lem:transfer} reduces to $1-R(\epsilon)$ for the $\ell_2$ version of \Cref{prop:single}: even an example built on our exact mean still faces the disagreement of the predictor that answers. A method-aware surrogate, trained with our procedure on its own base network and differing from our deployed configuration in its loss weights, adapter depth, or backbone, crafts its examples against its own mean response. Its decision direction need not match ours, and the disagreement that decides transfer is ours, along its direction, not its own.

\begin{proposition}[Large-radius transfer limit under decision-direction mismatch]\label{prop:replica}
Under \Cref{ass:linear,ass:gauss}, let the defense covariance be aligned plus isotropic, $\Sigma=\tau^2\hat w\hat w^\top+s_\perp^2I$ with $\tau,s_\perp>0$, where $s_\perp^2$ is the residual disagreement outside the decision direction. An example crafted by a surrogate at angle $\theta$ transfers with a probability that increases with the radius and approaches
\begin{equation}\label{eq:transfer-limit}
P_{\mathrm{trans}}^{\infty}(\theta)=\Phi\!\left(\frac{\|\bar w\|_2\cos\theta}{\sqrt{\tau^2\cos^2\theta+s_\perp^2}}\right)
\end{equation}
from below, so $P_{\mathrm{trans}}^{\infty}(\theta)$ bounds transfer at every radius. Both this bound and the transfer probability at every radius decrease strictly as $\theta$ grows.
\end{proposition}

\begin{proof}
Here $\hat w_{\mathrm{sur}}^\top\Sigma\hat w_{\mathrm{sur}}=\tau^2\cos^2\theta+s_\perp^2=:D(\theta)^2$, so by \Cref{lem:transfer}
\[
P_{\mathrm{trans}}(\epsilon)=\Phi\!\left(\frac{\|\bar w\|_2\cos\theta}{D(\theta)}-\frac{\bar\mu_0}{\epsilon\,D(\theta)}\right).
\]
The second term is negative and vanishes as $\epsilon\to\infty$, so $P_{\mathrm{trans}}$ increases with $\epsilon$ and approaches $P_{\mathrm{trans}}^{\infty}(\theta)$ from below. For the dependence on $\theta$, write $c=\cos\theta\in[0,1]$ and let $g(c)=(\epsilon\|\bar w\|_2c-\bar\mu_0)/(\epsilon\sqrt{\tau^2c^2+s_\perp^2})$ be the argument of $\Phi$. Then
\[
\frac{dg}{dc}=\frac{\epsilon\|\bar w\|_2\,s_\perp^2+\bar\mu_0\tau^2c}{\epsilon\,(\tau^2c^2+s_\perp^2)^{3/2}}>0,
\]
and the argument of $P_{\mathrm{trans}}^{\infty}$, $\|\bar w\|_2c/\sqrt{\tau^2c^2+s_\perp^2}$, has derivative $\|\bar w\|_2s_\perp^2/(\tau^2c^2+s_\perp^2)^{3/2}>0$. Both arguments increase with $c$ and hence decrease strictly in $\theta$ on $[0^\circ,90^\circ]$.
\end{proof}

This covariance satisfies the condition of \Cref{prop:ceiling}, and the two results agree: even a surrogate aligned with our mean ($\theta=0$) is bounded by $\Phi(\|\bar w\|_2/\sqrt{\tau^2+s_\perp^2})<1$, which leaves robustness above the floor $\Phi(-\|\bar w\|_2/\tau)$. At $\theta=90^\circ$ the bound equals $1/2$, but transfer reaches it only in the limit of infinite radius: at radius $\epsilon$, a perturbation orthogonal to $\hat w$ does not move the mean and transfers with probability $\Phi(-\bar\mu_0/(\epsilon s_\perp))$, through our residual disagreement alone. Between the two, misalignment reduces transfer at every radius because it cuts the mean movement in proportion to $\cos\theta$, while the disagreement it induces falls more slowly, since its isotropic part does not depend on direction. \Cref{app:probe-measurements} tests this trend on the trained network.

In a multiclass, multilayer network these mismatches compound. A surrogate with adapters at a different depth forms its gradient statistics in a different representation and propagates them through a different inter-layer Jacobian, which rotates its decision direction, and the margin gradient itself varies with the class pair. The diagnostic probes of \Cref{app:probe-measurements} bear this out: restricting the adapters to the last one or two blocks, with the base and objective unchanged, already moves $\theta$ beyond $84^\circ$, nearly as far as replacing the backbone.

\paragraph{Differentiable proxies.} Backward Pass Differentiable Approximation (BPDA) circumvents a defense by replacing a non-differentiable or obfuscated component with a differentiable proxy, thereby recovering a usable gradient \citep{obfuscated}. \sysname has no such component: every predictor is smooth and exactly differentiable, and the interface applies no non-differentiable transform to a fixed network. What remains for BPDA is to replace the per-query selection by a deterministic proxy and attack the proxy.

\begin{corollary}[Differentiable proxies reduce to transfer]\label{lem:bpda}\label{app:bpda}
Suppose the adversary replaces the per-query selection $\psi\sim q_\phi$ by a deterministic differentiable proxy $\tilde f$ and attacks $\tilde f$ with its gradient. Its example is that of a fixed surrogate with decision direction $\hat w_{\tilde f}=\nabla\tilde f/\|\nabla\tilde f\|$, so it transfers with the probability of \Cref{lem:transfer} at $\cos\theta=\hat w^\top\hat w_{\tilde f}$. The proxy $\tilde f=\bar s$ recovers the attack on our mean, with success $1-R(\epsilon)$, and under the conditions of \Cref{prop:ceiling} no proxy lowers robustness below its floor.
\end{corollary}
\begin{proof}
A gradient attack on a fixed proxy moves along the proxy's decision direction, so it reaches $x^\star=-\epsilon\hat w_{\tilde f}$, the setting of \Cref{lem:transfer} with $\hat w_{\mathrm{sur}}=\hat w_{\tilde f}$. For $\tilde f=\bar s$, $\hat w_{\tilde f}=\hat w$ and \Cref{lem:transfer} gives $1-R(\epsilon)$. The last claim is \Cref{cor:anti-masking}.
\end{proof}

\begin{remark}\label{rem:bpda}
BPDA and straight-through estimators recover a gradient that a defense hides. \sysname hides none: the adversary may differentiate any predictor exactly. What it cannot do is make the predictor it differentiates be the predictor that answers the next query. Whatever proxy it differentiates, it attacks a fixed function and faces the transfer problem of \Cref{lem:transfer}.
\end{remark}

\subsection{Connection to Neural Predictors}
\label{app:linearization}

The analysis above is stated for linear predictors. This section gives its correspondence with the trained network and the measurements that the correspondence enables.

Linearizing each predictor at the clean input $x_0$ gives $s_\psi(x)\approx s_\psi(x_0)+g_\psi^\top(x-x_0)$ with $g_\psi=\nabla_x s_\psi(x_0)$. This is the model of \Cref{ass:linear} with its reference point at the clean input, as in \Cref{app:alignment,app:transfer}. The mean and covariance of the slopes play the roles of $\bar w$ and $\Sigma$, $\bar w\mapsto\bar g:=\mathbb E_\psi[g_\psi]$ and $\Sigma\mapsto\Sigma_g:=\operatorname{Cov}_\psi(g_\psi)$, and the intercepts are the predictors' clean margins, which the clean-consistency term drives toward a common value, the fixed bias $b=\bar\mu_0$. The mean-gradient attack of \eqref{eq:mean-attack} moves along $u=-\operatorname{sign}(\bar g)$, and the disagreement it induces at radius $\epsilon$, the attack-induced disagreement of \Cref{sec:exp:theory}, has standard deviation $\epsilon\sqrt{u^\top\Sigma_g u}$.

The correspondence has no free parameters: every quantity in the analysis is a statistic of the margins and gradients of the deployed predictors. Each result is therefore testable on the trained network at the level at which it is stated. \Cref{prop:single} is a closed-form prediction and is tested input by input; the mean margin and disagreement it takes as inputs are read from the measured margins at $x^\star$, which include any residual clean offset and curvature, so this test does not depend on the linearization (\Cref{app:single-query-diagnostics}). \Cref{prop:ceiling} rests on disagreement concentrated along the attack direction and implies that disagreement grows as the attack proceeds; both are measured, through the gradient variance along $u$ relative to random directions and through the attack-induced disagreement (\Cref{app:disagreement-diagnostics}). \Cref{prop:replica} states a monotone relation between the decision-direction angle and transfer, which the diagnostic probes test under controlled changes of that angle (\Cref{app:probe-measurements}). The linearization itself is local, and \Cref{app:assumption-checks} measures how much of each predictor's margin variation along the attack direction it accounts for.

\paragraph{Multiclass margins.}\label{app:multiclass}
With more than two classes, the margin of predictor $\psi$ is the correct-versus-runner-up margin $\mu_\psi(x)=s^{(y)}_\psi(x)-\max_{k\neq y}s^{(k)}_\psi(x)$, which is positive exactly when $\psi$ is correct. All results above apply to this margin unchanged in form, with $\bar g$ and $\Sigma_g$ the mean and covariance of its gradient; this is the margin used in all measurements of \Cref{app:single-query-diagnostics,app:disagreement-diagnostics,app:probe-measurements}.

\subsection{Empirical Validation of the Analysis}
\label{app:empirical-validation}

This section tests the analysis on the trained defense, following the three questions of \Cref{sec:exp:theory}. Unless stated otherwise the setting is that of \Cref{tab:mechanism}: CIFAR-10 with ResNet-50, $256$ test inputs, and the $K=50$ predictors of the deployed pool. For each input, the attacked point $x^\star=x_0+\epsilon u$ with $\epsilon=0.05$ is formed from the mean margin gradient at the clean input, as in \eqref{eq:mean-attack}, and all margins are the correct-versus-runner-up margins of \Cref{app:linearization}. Each result is tested at the level at which it is stated: \Cref{prop:single} as a numerical prediction (\Cref{app:single-query-diagnostics}), \Cref{prop:ceiling} through the concentration and growth of disagreement it requires (\Cref{app:disagreement-diagnostics}), and \Cref{prop:replica} through the monotone relation between decision-direction angle and transfer (\Cref{app:probe-measurements}). \Cref{app:assumption-checks} checks the modeling approximations themselves.

\subsubsection{Predicting Single-Query Robustness}
\label{app:single-query-diagnostics}

At each attacked point we measure the mean margin and the disagreement across the $K$ predictors, insert them into \Cref{prop:single}, and compare the predicted robustness with the fraction of predictors that classify $x^\star$ correctly. Averaged over inputs, prediction and measurement agree to within $4\times10^{-4}$ for every defense (\Cref{tab:mechanism-full}); for \sysname, the prediction is $0.3595$ and the measured robustness $0.3599$.

\begin{figure}[t]
\centering
\includegraphics[width=0.5\linewidth]{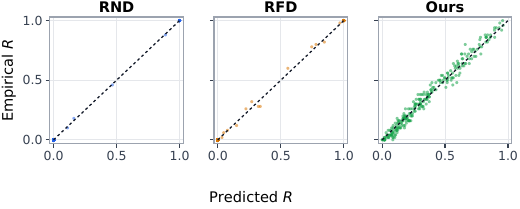}
\caption{Per-input calibration of \Cref{prop:single}. For each of $256$ inputs we form the attacked point $x^\star$, evaluate the $K=50$ predictors of the deployed pool at that point, and compute two numbers from the same evaluation: the predicted robustness $\Phi(\bar s(x^\star)/\sigma_\star)$ from the measured mean margin and disagreement, and the empirical robustness, the fraction of predictors that still classify $x^\star$ correctly. Each marker is one input; the dashed line is $y=x$. The undefended model is omitted because it is deterministic ($\sigma_\star=0$), so every input sits at $0$ or $1$ by construction; its aggregate agreement is reported in \Cref{tab:mechanism}.}
\label{fig:calibration}
\end{figure}

\Cref{fig:calibration} repeats the comparison input by input. The markers follow the diagonal for all three randomized defenses, without the systematic curvature that cancelling errors would produce, so the aggregate agreement reflects a per-input prediction.

The panels also show what the aggregate numbers hide. For RND the per-input robustness is close to $0$ or $1$: its disagreement at the attacked point is small compared with the margin the attack removes, as \Cref{lem:inputnoise} predicts when the noise is small relative to that margin, so $\Phi$ saturates and each input is either certainly lost or certainly safe. Its aggregate robustness of $0.069$ therefore counts the inputs the attack fails to reach rather than a per-query survival probability. \sysname instead populates the whole diagonal: its aggregate robustness of $0.36$ comes from inputs that survive each query with intermediate probability, the regime in which disagreement at $x^\star$ is comparable to the mean margin and the denominator of \Cref{prop:single} decides the outcome.

\begin{table}[t]
\caption{Full version of \Cref{tab:mechanism} (CIFAR-10, ResNet-50; $\ell_\infty$, $\epsilon=0.05$; 256 inputs, $K=50$). Pred.\ $R$ follows \Cref{prop:single} from the measured mean margin and disagreement at $x^\star$, and Emp.\ $R$ is the fraction of predictors that classify $x^\star$ correctly, both averaged over inputs. $\|\bar g\|$ is the norm of the mean margin gradient at the clean input. The last two columns are the variances of the margin gradient projected onto the unit attack direction and onto random clean directions. The undefended model is deterministic, so its disagreement vanishes.}
\label{tab:mechanism-full}
\begin{center}
\footnotesize
\begin{tabular}{lccccc}
\toprule
Defense & Pred.\ $R$ & Emp.\ $R$ & $\|\bar g\|$ & Var.\ along $u$ & Var.\ along clean dir. \\
\midrule
Undefended & 0.0898 & 0.0898 & 45.85 & 0.00 & 0 \\
RND        & 0.0689 & 0.0688 & 17.26 & 3.60 & $1.05\times10^{-2}$ \\
RFD        & 0.0912 & 0.0914 & 45.58 & 5.27 & $1.50\times10^{-4}$ \\
\sysname   & 0.3595 & 0.3599 & 5.46  & 5.52 & $3.92\times10^{-4}$ \\
\bottomrule
\end{tabular}
\end{center}
\end{table}

\subsubsection{Disagreement along Adversarial Directions}
\label{app:disagreement-diagnostics}

\Cref{prop:ceiling} requires disagreement concentrated along the direction the attack takes and growing as the attack proceeds. The directional columns of \Cref{tab:mechanism-full} measure the first property at the clean input. For \sysname, the gradient variance along the attack direction exceeds that along random directions by four orders of magnitude. RND illustrates the alternative analyzed in \Cref{app:inputnoise}: it spends $27\times$ more variance on random directions than \sysname while achieving less along the attack direction.

\Cref{fig:sigma-growth} measures the second property through the attack-induced disagreement $\sigma_\Delta(\epsilon)$, the spread across predictors of the change in margin from $x_0$ to $x^\star(\epsilon)$. This is the quantity the linear model identifies with the effect of the attack, $\epsilon\sqrt{u^\top\Sigma_g u}$ (\Cref{app:linearization}); the spread of the margins themselves also contains the clean offset between predictors, which carries no information about the attack and which the attack compresses toward zero. For \sysname, $\sigma_\Delta$ rises rapidly and stays near $0.53$ of the median clean margin from $\epsilon=0.02$ through the largest radius tested. RND, whose disagreement is fixed by the injected noise, settles near $0.08$ and, if anything, decays; RFD grows slowly to about $0.15$, more than three times below \sysname at every radius tested.

The growth saturates beyond $\epsilon\approx0.02$. This saturation is consistent with the increasing departures from local linearity observed over wider neighborhoods of the clean input (\Cref{app:assumption-checks}). What robustness at a given radius requires is disagreement at $x^\star$ comparable to the mean margin, and at $\epsilon=0.05$, well beyond the saturation point, \Cref{app:single-query-diagnostics} confirms this input by input. \sysname therefore shows both properties that \Cref{prop:ceiling} requires; RND's disagreement is far less concentrated and does not grow, and RFD's grows far more slowly.

\subsubsection{Directional Mismatch and Transfer}
\label{app:probe-measurements}

\Cref{prop:replica} proves that, under the model assumptions, transfer at a fixed radius decreases as a surrogate's decision direction turns away from that of the deployed predictor distribution. We test this prediction using diagnostic probes that vary different sources of surrogate mismatch: the base checkpoint and random seed, the cross-vulnerability weight, the adapter depth, or the backbone. The independent-base probes retain the deployment architecture and defense configuration but use independently trained base weights and different random seeds. The loss-weight and adapter-depth probes hold the target base checkpoint fixed, allowing us to isolate configuration-induced changes in the decision direction; the backbone probes are the method-aware backbone surrogates of \Cref{tab:adaptive_replica}, each trained on its own base. For each probe, we measure $\theta$, the angle between its mean margin gradient and that of the deployment at the clean input, together with the per-query rate at which PGD examples crafted on the probe transfer to the deployed predictor pool. The results are reported in \Cref{tab:probe-full}.

\begin{table}[t]
\centering
\caption{Diagnostic probes: decision-direction mismatch
versus transfer (CIFAR-10, ResNet-50 target;
$\ell_\infty$, $\epsilon=0.05$, PGD on the probe,
$50$ steps).
Independent-base probes retain the deployment
architecture and defense configuration but use
independently trained base weights and different
random seeds.
Loss-weight and adapter-depth probes share the
deployed base to isolate configuration changes.
Backbone probes are the method-aware surrogates of
\Cref{tab:adaptive_replica}.
$\theta$ is the angle between the mean margin
gradients of the probe and deployment at the clean
input, averaged over inputs;
\emph{Transfer} is the per-query success rate
against the deployed pool;
\emph{Probe clean} is the probe's own clean accuracy.}

\label{tab:probe-full}
\small
\begin{tabular}{lccc}
\toprule
Probe differs in & $\theta$ & Transfer & Probe clean \\
\midrule
Independent base (seed 1234)
    & $86.93^\circ$ & 0.437 & 0.922 \\
Independent base (seed 5678)
    & $87.05^\circ$ & 0.443 & 0.961 \\
Cross-vulnerability weight ($\lambda_c=1$)
    & $73.71^\circ$ & 0.492 & 0.934 \\
Cross-vulnerability weight ($\lambda_c=2$)
    & $75.44^\circ$ & 0.547 & 0.887 \\
Cross-vulnerability weight ($\lambda_c=3$)
    & $76.93^\circ$ & 0.504 & 0.867 \\
Adapter depth (layer4)
    & $85.58^\circ$ & 0.427 & 0.953 \\
Adapter depth (layer3--4)
    & $84.74^\circ$ & 0.398 & 0.953 \\
Backbone (WRN-28-10)
    & $89.03^\circ$ & 0.374 & 0.938 \\
Backbone (VGG-16)
    & $88.58^\circ$ & 0.457 & 0.875 \\
Backbone (ViT-B/16)
    & $88.70^\circ$ & 0.450 & 0.957 \\
\bottomrule
\end{tabular}
\end{table}

\paragraph{Independent-base probes.}
Even when the architecture and defense configuration match the deployment, the two independently trained ResNet-50 probes exhibit substantial directional mismatch, with angles of $86.93^\circ$ and $87.05^\circ$ and transfer rates of $0.437$ and $0.443$, respectively. These results show that substantial directional mismatch can arise without architectural or configuration changes, consistent with our threat model in which the deployed base weights remain private.

\paragraph{Loss-weight probes.}
We first vary only the cross-vulnerability weight $\lambda_c$ and retrain the probe while keeping the base checkpoint, architecture, adapter placement, and remaining training setup fixed. Across $\lambda_c\in\{1,2,3\}$, the mean decision-direction angle remains in a relatively narrow range of $73.71^\circ$--$76.93^\circ$, and the corresponding transfer rates cluster between $0.492$ and $0.547$. These probes establish a controlled moderate-mismatch regime in which changes to the training objective alter the learned predictor distribution while leaving the first-order decision direction at a comparable level of alignment.

\paragraph{Structural directional mismatch.}
Changing the adapter placement or backbone produces a substantially larger directional shift. The adapter-depth probes move $\theta$ beyond $84^\circ$, with transfer rates of $0.398$--$0.427$, while changing the backbone moves $\theta$ to approximately $89^\circ$ and yields transfer rates of $0.374$--$0.457$. Thus, relative to the loss-weight probes, structural changes consistently move the surrogate into a larger-mismatch regime and are accompanied by a further reduction in transfer. Notably, restricting adaptation to the last one or two residual stages is already sufficient to produce nearly the same directional separation and transfer reduction as replacing the backbone entirely.

\paragraph{Agreement with \texorpdfstring{\Cref{prop:replica}}{Proposition 3}.}
All probes are evaluated under the same perturbation budget, $\epsilon=0.05$, providing a fixed-budget test of the directional-mismatch effect predicted by \Cref{prop:replica}. Across probe families, probes whose mean decision directions remain around $74^\circ$--$77^\circ$ transfer at approximately $0.50$, whereas probes with mismatch beyond $84^\circ$ yield lower transfer rates of $0.374$--$0.457$. The same shift appears whether the additional mismatch is induced by independent base weights and random seeds, adapter placement, or a change of backbone, showing that the effect is not specific to a single source of surrogate variation. Taken together, these measurements support the mechanism captured by \Cref{prop:replica}: greater separation between the surrogate and deployed decision directions suppresses adversarial transfer. The aligned-plus-isotropic model provides a tractable analytic form for this effect, while the neural-network measurements reproduce the same qualitative dependence across independently constructed probe families.

\subsection{Checks of the Modeling Assumptions}
\label{app:assumption-checks}

The analysis uses two approximations: the Gaussian projection of \Cref{ass:gauss} and the local linearity behind \Cref{ass:linear}. We check both in the setting of \Cref{app:empirical-validation}.

\begin{figure}[t]
\centering
\includegraphics[width=0.5\linewidth]{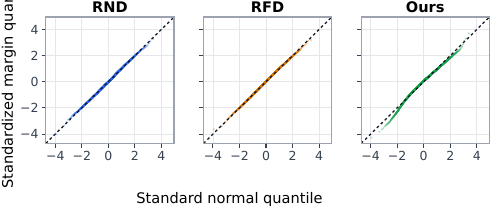}
\caption{Gaussian projection of predictor margins at the attacked point (\Cref{ass:gauss}). For each input we standardize the margins of the $K=50$ predictors at $x^\star$ by their own mean and standard deviation and pool across the $256$ inputs ($12{,}800$ values per defense); the dashed line is the standard normal. RND, whose margin perturbation is to first order the Gaussian projection of its input noise, serves as a reference for the procedure.}
\label{fig:qq}
\end{figure}

\paragraph{Gaussian projection.} \Cref{fig:qq} pools the predictor margins at $x^\star$, standardized per input, and compares them with the standard normal. All three defenses follow the reference line through the bulk of the distribution, and \sysname departs mildly in both tails, toward slightly heavier tails than normal. RND, whose margin perturbation is to first order the Gaussian projection of its input noise, follows the line throughout, confirming that the procedure introduces no departure of its own. Tail departures affect $\Phi(\bar s/\sigma_\star)$ only where its argument is large, that is, where the predicted robustness is near $0$ or $1$ and is set by the mean margin alone; the per-input calibration of \Cref{fig:calibration} shows no systematic deviation there. The Gaussian projection therefore converts the measured mean and disagreement into a probability accurately wherever the disagreement matters.

\begin{table}[t]
\caption{Local linearity of predictor margins along the attack direction, testing \Cref{ass:linear}. For each of $128$ inputs and $10$ sampled predictors we evaluate the margin on a symmetric grid of points $x+t\,u$ along the attack direction, fit a line, and record its $R^2$ ($1{,}280$ curves per row). Rows differ in the half-width of the neighborhood. \emph{Low-$R^2$ fraction} is the share of curves with $R^2<0.5$; for that subset we also refit a quadratic and report its median $R^2$, which indicates whether the departures reflect smooth curvature or noise, and the median clean margin, which indicates whether they concentrate near the decision boundary.}
\label{tab:linearity}
\begin{center}
\begin{tabular}{lcccccc}
\toprule
\multirow{2}{*}{\raisebox{-0.2em}{Half-width}} & \multicolumn{3}{c}{Linear fit $R^2$} & \multicolumn{3}{c}{Low-$R^2$ subset} \\
\cmidrule(lr){2-4}\cmidrule(lr){5-7}
 & p10 & median & p90 & fraction & quad.\ $R^2$ & clean margin \\
\midrule
$0.5\epsilon$ & 0.285 & 0.856 & 0.977 & 15.6\% & 0.796 & 2.54 \\
$0.3\epsilon$ & 0.580 & 0.955 & 0.994 & \phantom{0}8.4\% & 0.930 & 2.83 \\
\bottomrule
\end{tabular}
\end{center}
\end{table}

\paragraph{Local linearity.} \Cref{tab:linearity} measures how much of each predictor's margin variation along the attack direction a straight line accounts for, over windows whose width is comparable to the perturbation itself. At half-width $0.3\epsilon$ the median curve is linear to $R^2=0.955$, with $90\%$ of curves above $0.580$; at half-width $0.5\epsilon$ the median falls to $0.856$ and the low-$R^2$ fraction nearly doubles, as expected of a local approximation. The remaining departures are smooth curvature rather than noise: at half-width $0.3\epsilon$, a quadratic fits the low-$R^2$ curves with median $R^2$ $0.930$, and their median clean margin, $2.83$, is close to the overall median of $2.98$, so they are not concentrated near the decision boundary. The linearization is used to interpret the measured quantities through the gradient statistics of \Cref{app:linearization}; the test of \Cref{prop:single} in \Cref{fig:calibration} uses measured margins and does not rely on it.

\clearpage

\section{Additional Experimental Details and Results}
\label{sec:app:exp}
This appendix collects the material deferred from \Cref{sec:exp}: exact baseline and attack configurations, the adapter placement per architecture, default-configuration numbers for the tunable defenses, and full per-architecture result tables.

\subsection{Implementation Details for Our Defense}
\label{app:ours-impl-details}

This section gives the settings needed to reproduce each configuration of \sysname: the base checkpoints, the adapter and training settings, and the serving implementation. \Cref{tab:app-ours-hparams} describes the reference configurations used to reproduce the experiments.
These disclosures do not expand the deployment-time adversary knowledge defined in \Cref{sec:threat}. In the evaluated black-box deployment, the target base weights, learned adapter parameters, realized pool, and instance-specific configuration remain unavailable through the prediction interface.

\paragraph{Base checkpoints.} Every configuration freezes a clean base network that is not adversarially trained; \Cref{sec:exp:at} attaches the defense to an adversarially trained base instead. In deployment the base should remain private, as for any model served as a black box; a defender starting from a public checkpoint can fine-tune it.

\paragraph{Adapter and training settings.} Depth lists the residual layers (groups for WRN-28-10) that carry adapters, and coverage lists the convolutions adapted within them. For each configuration, \Cref{tab:app-ours-hparams} gives the adapter rank $r$, the depth and coverage, the number $M$ of predictors sampled per training step, and the optimization settings; $\lambda_{\mathrm{c}}$, $\lambda_{\mathrm{v}}$, and $\beta$ weight the cross-vulnerability, clean-consistency, and KL terms of the training objective. For the ImageNet WRN-101-2 configuration we additionally make the affine parameters of the batch-normalization layers stochastic, drawing their perturbation from an $8$-dimensional latent variable with scale $\sigma_{\mathrm{BN}}=3.5{\times}10^{-4}$ and training it with the adapters under the same objective; the other three configurations keep these parameters fixed.

\paragraph{Serving.} Online mutation draws the low-rank factors afresh. To reduce latency, the main experiments store $K$ draws and sample one uniformly with replacement per request. Each cached draw occupies about $1$\,MB on CIFAR-10 with ResNet-50. Both implementations evaluate one variant per request. \Cref{app:pool} reports the corresponding accuracy, storage, and latency.

\begin{table*}[t]
\footnotesize
\caption{Implementation and adapter-training settings of \sysname for each configuration, reported for reproducibility. $\lambda_{\mathrm{c}}$, $\lambda_{\mathrm{v}}$, and $\beta$ weight the cross-vulnerability, clean-consistency, and KL terms of the training objective. Depth lists the residual layers (groups for WRN-28-10) that carry adapters; coverage lists the adapted convolutions within each adapted block, by their index inside the block: $^{\dagger}$\texttt{conv1/3} in layers 1--2 and \texttt{conv1/2/3} in layers 3--4; $^{\ddagger}$\texttt{conv1/2} and the shortcut convolutions; $^{\S}$stochastic BN affine parameters in addition. The optimizer is AdamW throughout.}
\label{tab:app-ours-hparams}
\begin{center}
\begin{tabular}{lcccc}
\toprule
\multirow{2}{*}{\raisebox{-0.2em}{Setting}} & \multicolumn{2}{c}{CIFAR-10} & \multicolumn{2}{c}{ImageNet} \\
\cmidrule(lr){2-3}\cmidrule(lr){4-5}
 & WRN-28-10 & ResNet-50 & WRN-101-2 & ResNet-50 \\
\midrule
Adapter rank $r$ & 10 & 4 & 1 & 2 \\
Depth & stem, groups 2--3 & layers 1--4 & layers 1--4 & layers 1--4 \\
Coverage & \texttt{conv1/2}$^{\ddagger}$ & mixed$^{\dagger}$ & \texttt{conv1/2/3}$^{\S}$ & mixed$^{\dagger}$ \\
Pool size $K$ & 50 & 50 & 20 & 20 \\
Samples/step $M$ & 3 & 2 & 2 & 2 \\
Epochs & 10 & 8 & 3 & 2 \\
Learning rate & $2.3{\times}10^{-4}$ & $2.5{\times}10^{-4}$ & $4.0{\times}10^{-5}$ & $4.5{\times}10^{-5}$ \\
$\lambda_{\mathrm{c}},\lambda_{\mathrm{v}},\beta$ & $(4.0,0.065,0.05)$ & $(1.9,0.036,0.18)$ & $(1.15,0.018,0.80)$ & $(1.20,0.018,0.70)$ \\

\bottomrule
\end{tabular}
\end{center}
\end{table*}

\subsection{Baseline Configurations and Reproduction}
\label{sec:app:baselines}

We follow each baseline's original configuration where possible and use a project-native reproduction when no public checkpoint exists for the required backbone; \Cref{tab:app-baseline-cfg} lists the settings. RND uses input noise of standard deviation $\sigma=0.02$ on every dataset, and RFD uses the configuration of its official implementation; the resulting clean-accuracy drops are reported in \Cref{sec:exp:setup} (\Cref{tab:main}). In the main tables, every defense is built on the same clean base rather than an adversarially trained one. IG-BNN is designed to start from an adversarially trained network, and \Cref{sec:exp:at} evaluates it on such a base. The two Bayesian baselines also differ in how they use their posterior at inference, which matters for EOT accounting: IG-BNN averages the logits of a fixed particle set and is therefore deterministic across repeated queries, whereas Adv-BNN samples its posterior at every forward pass and remains stochastic.

\begin{table*}[t]
\footnotesize
\caption{Baseline configurations used in \Cref{sec:exp}. Clean and robust accuracies for every method are reported in the main result tables.}
\label{tab:app-baseline-cfg}
\begin{center}
\begin{tabular}{@{}p{0.10\textwidth}p{0.44\textwidth}p{0.38\textwidth}@{}}
\toprule
Defense & Configuration & Source \& notes \\
\midrule
RND
& Input-space Gaussian noise with $\sigma=0.02$ in $[0,1]$ pixel space, followed by clipping; identical on CIFAR-10 and ImageNet.
& Project-native implementation following~\citep{rnd}; no trained checkpoint required. \\
\addlinespace
RFD
& Feature-space Gaussian noise, with the noise strength and perturbed layers of the official implementation.
& Project-native reproduction of~\citep{rfd}, following its official implementation. \\
\addlinespace
AAA
& Official AAALinear defaults: attractor interval $6$, reverse step $1$, $100$ optimization iterations, calibration-loss weight $5$, learning rate $0.1$, temperature $1$, input quantization enabled.
& Port of the official implementation~\citep{aaa}. Deterministic, so a single response is used for judging. \\
\addlinespace
IG-BNN
& Ten particles initialized from the clean base with small perturbations and trained with the information-gain objective and SVGD-style repulsion; inference returns the mean particle logit.
& Reproduction of~\citep{ig-bnn} on the clean base; the adversarially trained base for which it is designed is evaluated in \Cref{sec:exp:at}. Deterministic at inference, so repeated queries are collapsed while the EOT cost is still charged to the interface-query count. \\
\addlinespace
Adv-BNN
& Bayesian convolution, batch-normalization, and linear layers with Gaussian posteriors (prior std $0.08$, init std $0.001$), initialized from the clean base and adversarially trained with PGD-10 at the corresponding radius, as in the original method; inference averages the softmax over $20$ posterior samples.
& Reproduction of~\citep{adv-bnn}, starting from the clean base. Stochastic at inference, so EOT is not collapsed. \\ \\
\bottomrule
\end{tabular}
\end{center}
\end{table*}

\subsection{Attack Configurations and Evaluation Protocol}
\label{sec:app:attacks}

\paragraph{Attack settings.} \Cref{tab:attack_config} lists every attack reported in \Cref{sec:exp:main,sec:exp:adaptive}. All attacks are untargeted and, except for HopSkipJump (\Cref{sec:app:eot_hsja_full}), operate in the $\ell_\infty$ ball of radius $\epsilon=0.05$ in $[0,1]$ pixel space. Query budgets follow \Cref{sec:threat}: $10^4$ queries per input for the score-based attacks and $2\times10^4$ for RayS; under EOT with $m$ responses per point, the interface-query budget is $m$ times the nominal budget. NES, Square, and RayS use the default hyperparameters of their public implementations. The transfer attacks run $50$ steps with step size $\epsilon/10$ on the surrogate, with the remaining hyperparameters of MI-FGSM, DI, and TI at their reference defaults~\citep{mifgsm,difgsm,tifgsm}. The single surrogate is the AugMix-trained ResNeXt ~\citep{robustbench,augmix,resnext}. The ensemble combines, with equal weights, four independent CIFAR-10 models: ResNet56~\citep{resnet}, VGG-16~\citep{vgg}, and MobileNet-V2~\citep{mobilenetv2}, and the WRN-28~\citep{wrn}. These surrogates all use architectures different from the target's; surrogates that share its architecture on an independently trained base are covered by the method-aware setting (\Cref{app:method_aware}), whose closest group matches our configuration except for the loss weights.

\paragraph{Evaluation protocol.} Score-based attacks use a fixed subset of $1{,}000$ test inputs and decision-based attacks a fixed subset of $200$, shared across defenses; transfer attacks use the full test set. An input is clean-eligible if the defense classifies it correctly, and robust accuracy is the fraction of clean-eligible inputs that remain correctly classified under attack. For a randomized defense, the final correctness outcome is determined by a strict majority of $9$ independent responses; for a deterministic defense, by its single response. The majority enters only the reported metric: it changes neither the queries the attacker issues nor the forward passes the defense performs, and the deployed defense never votes. Two measurements use a different rule and state it where they appear: the hard-label results of \Cref{sec:app:eot_hsja_full} report the fraction of inputs driven to a misclassification probability of at least $p$ (REACH@$p$), and the diagnostics of \Cref{app:empirical-validation} use fractions of pool predictors.

\paragraph{EOT and repeated runs.} NES-EOT averages the logits of $m$ responses before computing its loss (EOT-mean), whereas the gradient-free Square-EOT averages the margin losses of $m$ responses (EOT-loss); both are run with $m\in\{1,10,30\}$. EOT is a no-op for deterministic defenses; for IG-BNN the repeated queries are collapsed while their cost is still charged. The EOT results of \Cref{tab:eot} are the mean and sample standard deviation over five runs: the default seeds, two further attack seeds that change the sampling inside NES and Square, and two further defense seeds that change the injected noise of RND and RFD and the pool draw and routing of \sysname.  All other results, including those of \Cref{tab:main}, come from a single run with the default seeds and may therefore differ slightly from the five-run means of \Cref{tab:eot}.

\begin{table}[t]
\caption{Attack configurations. \emph{Queries / steps} is the nominal interface budget per input for query attacks and the number of optimization steps for transfer attacks; under EOT with $m$ responses per point the interface queries are $m$ times the nominal budget. \emph{Inputs} is the evaluation subset. The metric is robust accuracy, except REACH@$p$ for HSJA-EOT (\Cref{sec:app:eot_hsja_full}).}
\label{tab:attack_config}
\footnotesize
\begin{center}
\begin{tabular}{llllll}
\toprule
Attack & Feedback & Queries / steps & Inputs & Reported in & Notes \\
\midrule
NES & score & $10^4$ & 1,000 & \Cref{tab:main} & \\
Square & score & $10^4$ & 1,000 & \Cref{tab:main} & \\
RayS & hard label & $2\times10^4$ & 200 & \Cref{tab:main} & \\
\midrule
NES-EOT & score & $10^4$ & 1,000 & \Cref{tab:eot} & EOT-mean, $m\in\{1,10,30\}$ \\
Square-EOT & score & $10^4$ & 1,000 & \Cref{tab:eot,fig:sweeps} & EOT-loss, $m\in\{1,10,30\}$ \\
HSJA-EOT & hard label & $1.2\times10^4$ & 200 & \Cref{tab:eot_hsja_main} & $\ell_2$, EOT-majority oracle \\
\midrule
PGD & none & 50 steps & full test set & \Cref{tab:transfer,tab:adaptive_replica} & step size $\epsilon/10$ \\
MI-FGSM & none & 50 steps & full test set & \Cref{tab:transfer,tab:adaptive_replica} & step size $\epsilon/10$ \\
MI-DI-TI & none & 50 steps & full test set & \Cref{tab:transfer,tab:adaptive_replica} & step size $\epsilon/10$ \\
\bottomrule
\end{tabular}
\end{center}
\end{table}

\paragraph{Evaluation without majority verification}

To assess sensitivity to the verification protocol, we rerun the standard-query comparison with majority verification disabled throughout, retaining the clean-eligible subsets and random seeds of the corresponding main-table runs. NES and Square use single-response success checks, and RayS also uses single-response decisions during search. Final outcomes are determined from one response. This comparison jointly changes early stopping, the search feedback used by RayS, and outcome assessment. \Cref{tab:no_majority} reports the four randomized defenses. Across all twelve dataset--architecture--attack combinations, \sysname{} retains the highest conditional accuracy among these defenses. In these single runs, every entry differs from its corresponding majority-based result in Table~2 by at most 3.29 percentage points. The advantage over the evaluated randomized baselines therefore persists under the single-response attack protocol.

\begin{table}[t]
\centering
\small
\setlength{\tabcolsep}{4pt}
\caption{Conditional robust accuracy (\%) under standard query attacks with majority verification disabled throughout, including success checks, final outcome assessment, and the search decisions of RayS. Results are single runs on the same clean-eligible subsets as Table~2. Only randomized defenses are shown. WideResNet denotes WRN-28-10 on CIFAR-10 and WRN-101-2 on ImageNet. }
\label{tab:no_majority}
\begin{tabular}{llcccccc}
\hline
 & & \multicolumn{3}{c}{CIFAR-10}
   & \multicolumn{3}{c}{ImageNet} \\
Architecture & Defense
 & NES & Square & RayS
 & NES & Square & RayS \\
\hline
WideResNet
 & RND
 & 41.17 & 60.67 & 64.71
 & 59.85 & 70.38 & 73.37 \\
 & RFD
 & 34.11 & 62.32 & 61.58
 & 76.56 & 79.12 & 78.95 \\
 & Adv-BNN
 & 42.57 & 46.20 & 55.91
 & 58.33 & 77.19 & 81.41 \\
 & \sysname
 & \textbf{63.22} & \textbf{71.06} & \textbf{84.62}
 & \textbf{84.05} & \textbf{83.68} & \textbf{86.39} \\
\hline
ResNet-50
 & RND
 & 69.15 & 20.64 & 56.90
 & 52.33 & 62.89 & 70.30 \\
 & RFD
 & 71.90 & 38.31 & 60.87
 & 69.86 & 71.25 & 75.61 \\
 & Adv-BNN
 & 70.31 & 38.98 & 54.64
 & 33.50 & 62.82 & 73.29 \\
 & \sysname
 & \textbf{74.63} & \textbf{62.86} & \textbf{77.27}
 & \textbf{85.48} & \textbf{80.98} & \textbf{83.54} \\
\hline
\end{tabular}
\end{table}

\subsection{Full EOT-HopSkipJump Results}
\label{sec:app:eot_hsja_full}

\Cref{tab:eot_hsja_full} extends the reliability summary of \Cref{tab:eot_hsja_main} to three misclassification levels and reports the perturbation size at each.

\paragraph{Attack and oracle.} We run the $\ell_2$ version of HopSkipJump~\citep{hsja} on $200$ CIFAR-10 inputs against the ResNet-50 configuration of each defense, with a nominal budget of $1.2\times10^4$ oracle calls. For the randomized defenses (RND, RFD, Adv-BNN, and \sysname), each oracle call samples $15$ responses at the queried point and reports the point as adversarial if at least $8$ of them are misclassified, a strict majority; the interface-query budget is therefore $15$ times the nominal budget, $1.8\times10^5$. The deterministic defenses (the undefended base, AAA, and IG-BNN) return the same response to repeated queries and use a single response per call.

\paragraph{Metrics.} HopSkipJump minimizes the perturbation size rather than working within a fixed radius, so it eventually crosses the majority boundary on almost every input, and success alone says little about a defense. We therefore measure how reliably the attack misclassifies. The single-query misclassification probability of a point is estimated from $N=100$ fresh responses drawn independently of the attack's oracle; for \sysname these are uniform draws from the pool with replacement, an unbiased estimate of the misclassification probability of a single deployed query, and every randomized defense uses the same estimator. $\textsc{reach}@p$ is the fraction of inputs for which the attack finds a point whose estimated misclassification probability is at least $p$, and $L_2@p$ is the smallest normalized perturbation $\lVert\delta\rVert_2/\sqrt d$ that achieves it, averaged over the inputs that reach $p$. At $p=0.5$, the level the oracle targets, the point is selected among the candidates the attack retains, excluding its initialization; at $p\in\{0.7,0.9\}$, it is found by a ray search along the final optimization direction, with the probability re-estimated at every probe. Since $L_2@p$ averages only over reached inputs, it is comparable across defenses only at similar $\textsc{reach}@p$.

\begin{table}[t]
\caption{Full EOT-HopSkipJump results on CIFAR-10 with ResNet-50 ($200$ inputs). Each entry is $\textsc{reach}@p$, the percentage of inputs driven to a single-query misclassification probability of at least $p$ (lower is more robust), followed in parentheses by $L_2@p$, the smallest normalized perturbation $\lVert\delta\rVert_2/\sqrt d$ achieving it, averaged over those inputs (larger is more robust). $p=0.5$ is the majority boundary the oracle targets. $L_2@p$ is comparable across defenses only at similar $\textsc{reach}@p$. For the deterministic defenses the misclassification probability is $0$ or $1$, so both quantities are essentially independent of $p$.}
\label{tab:eot_hsja_full}
\begin{center}
\begin{tabular}{lccc}
\toprule
Defense & $p=0.5$ & $p=0.7$ & $p=0.9$ \\
\midrule
Undefended & 100.0 (0.162) & 100.0 (0.162) & 100.0 (0.162) \\
AAA        & 100.0 (0.151) & 100.0 (0.150) & 100.0 (0.150) \\
IG-BNN     & 100.0 (0.154) & 100.0 (0.154) & 100.0 (0.154) \\
\midrule
RND        & 100.0 (0.068) & 89.8 (0.072) & 66.3 (0.081) \\
RFD        & 100.0 (0.067) & 55.6 (0.080) & 30.4 (0.094) \\
Adv-BNN    & 98.5 (0.058)  & 40.9 (0.069) & 20.4 (0.085) \\
\sysname   & 97.8 (0.063)  & 19.4 (0.087) & 14.4 (0.131) \\
\bottomrule
\end{tabular}
\end{center}
\end{table}

\paragraph{Results.} The undefended base fixes the reference point: HopSkipJump reaches every input at every level, so any residual robustness reflects the defense rather than a weak attack. The deterministic defenses expose no margin of consistency. Their misclassification probability at any point is $0$ or $1$, so once the attack pays the boundary distance, the input is adversarial at every level: $\textsc{reach}@p$ is $100\%$ throughout, and $L_2@p$ is essentially independent of $p$, the small differences coming from the two search procedures. A large distance in this regime measures the raw boundary distance rather than resistance to the attack. AAA's distance, $0.150$--$0.151$, is close to that of the undefended base, $0.162$, consistent with its label-preserving post-processing, which leaves the hard-label boundary in place and offers no protection against a decision-based attack.

The randomized defenses behave differently. Near the clean boundary their randomness already flips the majority label, so $L_2@0.5$ is small and comparable, between $0.058$ and $0.068$. Driving an input to consistent misclassification requires larger perturbations, and fewer inputs remain reachable as $p$ grows. This growth is steepest for \sysname: its distance roughly doubles, from $0.063$ at $p=0.5$ to $0.131$ at $p=0.9$, against increases of at most $47\%$ for the other randomized defenses, and its $\textsc{reach}@0.9$ of $14.4\%$ is the lowest of all defenses. The attack thus crosses the majority boundary of \sysname about as easily as those of the other randomized defenses, but rarely turns the crossing into a reliable misclassification: fooling the majority, like fooling the mean, is not enough to fool the answering predictor reliably (\Cref{app:alignment}).

\subsection{DVERGE Reproduction and Supplementary Evaluation}
\label{sec:app:dverge}

\paragraph{Scope and reproduction.}
DVERGE was designed to improve ensemble robustness against transfer attacks rather than to defend against query-based attacks~\citep{dverge}. We exclude it from the main cross-dataset and cross-architecture comparison because our attempts to retrain it beyond its original CIFAR-10/ResNet-20 setting did not yield sufficiently stable or reproducible robustness. This difficulty is consistent with prior reports of substantial training variability in DVERGE and with the architecture-specific nature of its original implementation~\citep{dverge,dverge-hard1,dverge-hard2,dverge-hard3}. We therefore use the official ResNet-20 checkpoints with the default configuration. Their architecture differs from the ResNet-50 and WideResNet backbones of our main query evaluations. We compare these checkpoints under the common transfer attacks in \Cref{tab:transfer} and provide a separate ResNet-20 comparison under score-based EOT here.

\paragraph{Deployment and comparison.}
DVERGE-Ens follows the original method and averages members' softmax probabilities. DVERGE-Samp independently and uniformly selects one of the same trained members for each query, including EOT repetitions. This sampling extension is introduced here and is not part of DVERGE's original design. For this comparison, we train \sysname on the same clean ResNet-20 base provided by the official DVERGE implementation. Both DVERGE-Samp and \sysname answer each query with one predictor in a single forward pass. This comparison examines whether directly replacing DVERGE's aggregation with sampling can match the robustness of our learned predictor distribution.

\paragraph{Evaluation protocol.}
Following \Cref{sec:app:attacks}, we evaluate NES-EOT and Square-EOT on the same fixed subset of $1{,}000$ CIFAR-10 test inputs, using an $\ell_\infty$ radius of $\epsilon=0.05$, a nominal query budget of $10^4$, and $m\in\{1,10,30\}$ responses per attack point. NES-EOT averages logits before computing the loss, whereas Square-EOT averages per-response margin losses. EOT repetitions are counted as interface queries. Clean eligibility is determined by a single response. For randomized defenses, majority verification with nine responses is used for attack stopping and final outcome assessment; this evaluator-side verification does not alter the deployed inference rule. Robust accuracy is conditional on clean eligibility.

\begin{table}[t]
\centering
\small
\setlength{\tabcolsep}{5pt}
\caption{Clean accuracy and conditional robust accuracy (\%) on CIFAR-10 with ResNet-20. Here $m$ is the number of responses per attack point. DVERGE-Ens is deterministic, so only $m=1$ is reported; dashes indicate omitted redundant EOT evaluations.}
\label{tab:dverge-eot}
\begin{tabular}{@{}lc*{6}{r}@{}}
\toprule
Defense & Clean & \multicolumn{3}{c}{NES-EOT} & \multicolumn{3}{c}{Square-EOT} \\
\cmidrule(lr){3-5}\cmidrule(lr){6-8}
 & & $m=1$ & $m=10$ & $m=30$ & $m=1$ & $m=10$ & $m=30$ \\
\midrule
DVERGE-Ens  & 90.81 & 25.81 & -- & -- & 4.84 & -- & -- \\
DVERGE-Samp & 89.22 & 77.35 & 57.46 & 52.49 & 73.78 & 70.81 & 66.27 \\
\sysname    & 88.72 & \textbf{89.35} & \textbf{71.30} & \textbf{61.25} & \textbf{85.65} & \textbf{81.94} & \textbf{79.17} \\
\bottomrule
\end{tabular}
\end{table}

\paragraph{Results.}
\Cref{tab:dverge-eot} shows that sampling substantially improves DVERGE's robustness over its original ensemble deployment. Nevertheless, \sysname achieves higher robust accuracy at every tested $m$ under both attacks, with similar clean accuracy. At $m=30$, its gains over DVERGE-Samp are $12.90$ percentage points under Square-EOT and $8.76$ under NES-EOT. These results indicate that the gains of \sysname are not attributable to sampled inference alone: applying the same inference principle to DVERGE does not recover the robustness obtained by our learned attack-aligned disagreement.

\subsection{Method-Aware Surrogate Results}
\label{app:method_aware}

\Cref{tab:adaptive_replica_full} reports each method-aware surrogate of \Cref{sec:exp:adaptive} separately; \Cref{tab:adaptive_replica} condenses each group to the mean and the minimum over its surrogates and both values of $m$. 

\paragraph{Surrogate construction.} Method-aware means knowledge of the defense family and training procedure, not access to the deployed instance. Therefore each surrogate must instantiate the method independently rather than reuse the target base or trained adapters. The surrogates form three groups, ordered by decreasing agreement with the deployed configuration. The first matches it in everything except the loss weights, the closest replication of our deployment short of its trained weights. The second keeps the ResNet-50 architecture but places the adapters at a different depth: a near match at layers 1--4, layers 3--4, or layer 4 only. The third changes the backbone to WRN-28-10, VGG-16, or ViT-B/16; these three surrogates are also the backbone probes of \Cref{app:probe-measurements}, where their decision-direction angles are reported.

\paragraph{Attack settings.} Perturbations are crafted on each surrogate with PGD, MI-FGSM, and MI-DI-TI under the settings of \Cref{sec:app:attacks}, averaging each gradient step over $m\in\{1,10\}$ predictors sampled from the surrogate to account for its own randomness, and are evaluated on the full CIFAR-10 test set against the deployed ResNet-50 defense.

\paragraph{Results.} Across all surrogates, attacks, and values of $m$, robust accuracy ranges from $37.76\%$ to $63.69\%$, and raising $m$ from $1$ to $10$ changes it by at most $1.83$ points for any surrogate and attack. These surrogates are stronger than the generic ones in \Cref{tab:transfer}, but among them closer agreement with our configuration buys the attacker little: the closest replication, identical except for its loss weights and base, keeps robust accuracy above $42\%$ under every attack and performs about the same as the surrogates that differ in adapter depth. Together with the diagnostic probes of \Cref{app:probe-measurements}, where same-base probes occupy a substantially more aligned decision-direction regime than different-backbone probes, this indicates that matching our configuration more closely adds little without our base.

\begin{table}[t]
\caption{Robust accuracy (\%) against each method-aware surrogate (CIFAR-10, ResNet-50 defense, full test set); \Cref{tab:adaptive_replica} summarizes the three groups. Each surrogate applies our training procedure to its own independently trained base and differs from the deployed configuration in the factor named; groups are ordered by decreasing agreement with that configuration. Perturbations are crafted with PGD, MI-FGSM, and MI-DI-TI, averaging over $m$ sampled predictors of the surrogate per step. Higher is more robust.}
\label{tab:adaptive_replica_full}
\footnotesize
\begin{center}
\begin{tabular}{l@{\hspace{2em}}cccc}
\toprule
Surrogate & $m$ & PGD & MI-FGSM & MI-DI-TI \\
\midrule
\multicolumn{5}{l}{\emph{Different training loss weights}} \\
\addlinespace[0.2em]
\quad \multirow{2}{*}{\raisebox{-0.2em}{Otherwise identical}}
& 1  & 55.12 & 43.21 & 42.06 \\
& 10 & 54.59 & 42.76 & 42.51 \\
\midrule
\multicolumn{5}{l}{\emph{Different adapter depth}} \\
\addlinespace[0.2em]
\quad \multirow{2}{*}{\raisebox{-0.2em}{Near match (layer1--4)}}
& 1  & 54.85 & 43.37 & 42.37 \\
& 10 & 54.79 & 43.12 & 42.78 \\
\addlinespace[0.25em]
\quad \multirow{2}{*}{\raisebox{-0.2em}{Partial (layer3--4)}}
& 1  & 52.87 & 43.04 & 43.71 \\
& 10 & 53.09 & 42.98 & 44.05 \\
\addlinespace[0.25em]
\quad \multirow{2}{*}{\raisebox{-0.2em}{Last block only (layer4)}}
& 1  & 53.01 & 42.71 & 43.51 \\
& 10 & 52.88 & 42.58 & 43.92 \\
\midrule
\multicolumn{5}{l}{\emph{Different backbone}} \\
\addlinespace[0.2em]
\quad \multirow{2}{*}{\raisebox{-0.2em}{WRN-28-10}}
& 1  & 63.69 & 49.28 & 37.99 \\
& 10 & 61.86 & 49.01 & 37.76 \\
\addlinespace[0.25em]
\quad \multirow{2}{*}{\raisebox{-0.2em}{VGG-16}}
& 1  & 56.97 & 48.02 & 44.45 \\
& 10 & 56.94 & 48.11 & 44.45 \\
\addlinespace[0.25em]
\quad \multirow{2}{*}{\raisebox{-0.2em}{ViT-B/16}}
& 1  & 58.83 & 46.06 & 39.54 \\
& 10 & 57.36 & 46.36 & 39.72 \\
\bottomrule
\end{tabular}
\end{center}
\end{table}

\subsection{Ablation Studies}
\label{app:exp:ablation}

We examine how adapter placement and the cross-vulnerability weight affect robustness, and how the sampling implementation affects accuracy and inference cost. These experiments use CIFAR-10 with ResNet-50, the default perturbation radius and query budgets of \Cref{sec:threat}, and the evaluation protocol of \Cref{sec:exp:setup}, with NES at $m=1$ and Square at $m\in\{1,30\}$. Each entry is a single run with the default seeds (\Cref{sec:app:attacks}), so small differences between neighboring settings should not be over-read.

\subsubsection{Adapter Placement and Cross-Vulnerability Weight}
\label{sec:app:stage-sweep}
\label{sec:exp:ablation:stage}

\paragraph{Experimental setup.} \Cref{tab:app_stage_full} crosses six adapter placements with the cross-vulnerability weight $\lambda_{\mathrm c}\in\{0,1,2,3\}$, using the depth and coverage defined in \Cref{app:ours-impl-details}. With $1{\times}1$ convolutions, the depth covers layer 4, layers 3--4, layers 1--2, or layers 1--4. At full depth, we also add the $3{\times}3$ convolutions of layers 3--4, which gives the mixed coverage of \Cref{tab:app-ours-hparams}, or those of all layers. The remaining training settings follow \Cref{tab:app-ours-hparams}.

\begin{table}[t]
\footnotesize
\caption{Adapter placement crossed with the cross-vulnerability weight $\lambda_{\mathrm c}$ (CIFAR-10, ResNet-50; $\ell_\infty$, $\epsilon=0.05$; $1{,}000$ inputs; single runs). \emph{$3{\times}3$ deep} adds the $3{\times}3$ convolutions of layers 3--4, the mixed coverage of \Cref{tab:app-ours-hparams}; \emph{$3{\times}3$ all} adds them in all four layers. NES is run at $m{=}1$.}
\label{tab:app_stage_full}
\begin{center}
\begin{tabular}{llccccc}
\toprule
\multirow{2}{*}{\raisebox{-0.2em}{Depth}} 
& \multirow{2}{*}{\raisebox{-0.2em}{Coverage}} 
& \multirow{2}{*}{\raisebox{-0.2em}{$\lambda_{\mathrm c}$}} 
& \multirow{2}{*}{\raisebox{-0.2em}{Clean}} 
& \multicolumn{2}{c}{Square} 
& \multirow{2}{*}{\raisebox{-0.2em}{NES}} \\
\cmidrule(lr){5-6}
 &  &  &  & $m{=}1$ & $m{=}30$ &  \\
\midrule
\multirow{4}{*}{layer 4} & \multirow{4}{*}{$1{\times}1$}
  & 0 & 93.50 & 12.83 & \phantom{0}6.84 & 39.36 \\
& & 1 & 88.90 & 35.77 & 24.97 & 75.48 \\
& & 2 & 91.80 & 28.10 & 22.77 & 71.13 \\
& & 3 & 91.50 & 27.54 & 18.03 & 65.03 \\
\midrule
\multirow{4}{*}{layers 3--4} & \multirow{4}{*}{$1{\times}1$}
  & 0 & 93.50 & 20.32 & 10.59 & 51.34 \\
& & 1 & 93.30 & 11.58 & \phantom{0}7.72 & 42.66 \\
& & 2 & 93.30 & \phantom{0}6.86 & \phantom{0}5.04 & 30.44 \\
& & 3 & 93.70 & 10.35 & \phantom{0}8.00 & 41.84 \\
\midrule
\multirow{4}{*}{layers 1--2} & \multirow{4}{*}{$1{\times}1$}
  & 0 & 93.20 & 48.07 & 28.11 & 85.30 \\
& & 1 & 90.90 & 15.07 & 12.98 & 32.89 \\
& & 2 & 87.50 & 27.89 & 25.60 & 44.00 \\
& & 3 & 76.50 & 47.48 & 44.44 & 58.17 \\
\midrule
\multirow{4}{*}{layers 1--4} & \multirow{4}{*}{$1{\times}1$}
  & 0 & 93.70 & 52.61 & 28.18 & 85.70 \\
& & 1 & 92.10 & 35.07 & 28.88 & 56.46 \\
& & 2 & 88.70 & 63.13 & 57.16 & 76.89 \\
& & 3 & 83.50 & 75.33 & 71.14 & 84.07 \\
\midrule
\multirow{4}{*}{layers 1--4} & \multirow{4}{*}{$1{\times}1,3{\times}3$ deep}
  & 0 & 93.30 & 53.38 & 30.01 & 87.03 \\
& & 1 & 92.70 & 27.08 & 26.54 & 45.85 \\
& & 2 & 88.30 & 61.16 & 58.44 & 70.78 \\
& & 3 & 82.70 & 72.31 & 69.04 & 81.26 \\
\midrule
\multirow{4}{*}{layers 1--4} & \multirow{4}{*}{$1{\times}1,3{\times}3$ all}
  & 0 & 92.90 & 54.36 & 32.62 & 88.05 \\
& & 1 & 92.20 & 50.76 & 42.62 & 63.88 \\
& & 2 & 90.30 & 65.34 & 60.63 & 76.63 \\
& & 3 & 87.40 & 72.31 & 69.53 & 81.46 \\
\bottomrule
\end{tabular}
\end{center}
\end{table}

\paragraph{Adapter depth.} With coverage fixed to $1{\times}1$ convolutions, full-depth adaptation achieves the highest Square-EOT robust accuracy at every tested weight. At $\lambda_{\mathrm c}=2$, extending adaptation from layer 4 to layers 1--4 raises robust accuracy at $m=30$ from $22.8\%$ to $57.2\%$. Intermediate placements do not consistently interpolate between these results: adapting layers 3--4 can perform worse than adapting layer 4 alone. These findings support distributing adapters throughout the network and show that the effectiveness of cross-vulnerability training depends on where adaptation is allowed.

\paragraph{Convolution coverage.} At $\lambda_{\mathrm c}=2$, the three full-depth coverage settings achieve $57.16\%$, $58.44\%$, and $60.63\%$ robust accuracy under Square-EOT with $m=30$. These differences are smaller than the improvement obtained by extending adaptation across all layers, and at $\lambda_{\mathrm c}=3$ the three settings again remain close, from $69.04\%$ to $71.14\%$. Coverage matters more at other weights: at $\lambda_{\mathrm c}=1$, adding $3{\times}3$ convolutions throughout the network raises robust accuracy from $28.88\%$ to $42.62\%$. Coverage and the cross-vulnerability weight therefore need to be chosen jointly.

\paragraph{Cross-vulnerability weight.} Setting $\lambda_{\mathrm c}=0$ removes cross-vulnerability training while retaining the cross-entropy, KL, and clean-consistency terms. Across the three full-depth placements, raising $\lambda_{\mathrm c}$ from $0$ to $2$ lifts Square-EOT robust accuracy at $m=30$ from $28.2$--$32.6\%$ to $57.2$--$60.6\%$, at a cost of $2.6$--$5.0$ points of clean accuracy, and $\lambda_{\mathrm c}=3$ reaches $69.0$--$71.1\%$ with clean accuracy between $82.7\%$ and $87.4\%$. The robustness obtained without cross-vulnerability training is of a different kind. At $\lambda_{\mathrm c}=0$ it is high at $m=1$, where this setting gives the highest NES robust accuracy in every full-depth placement, but it does not survive averaging: Square robust accuracy falls from $52.6$--$54.4\%$ at $m=1$ to $28.2$--$32.6\%$ at $m=30$, whereas at $\lambda_{\mathrm c}=2$ it falls only from $61.2$--$65.3\%$ to $57.2$--$60.6\%$. This is the pattern of the noise-based defenses in \Cref{tab:eot}: randomness without structure obstructs gradient estimation at $m=1$ but averages out. Cross-vulnerability training trades part of this non-adaptive robustness, notably under NES, for robustness that survives averaging, consistent with its role of placing disagreement along adversarial directions. The transition is not monotone at small weights: at $\lambda_{\mathrm c}=1$, robustness at $m=1$ often falls below that at $\lambda_{\mathrm c}=0$, and in the full-depth placements the gain under averaging appears consistently only from $\lambda_{\mathrm c}=2$. A weak weight perturbs the model enough to cost some clean accuracy and the incidental robustness of unstructured randomness, but not enough to shape disagreement along adversarial directions.

For the main comparison, we select full-depth adaptation with mixed coverage and $\lambda_{\mathrm c}=1.9$. This choice keeps the clean-accuracy cost within the approximate operating point that \Cref{sec:exp:setup} uses for the randomized baselines, whereas larger weights buy robustness at a higher clean cost. The configuration reaches $88.71\%$ clean accuracy, $64.57\%$ and $61.52\%$ robust accuracy under Square at $m=1$ and $m=30$, and $73.37\%$ under NES (the $K=50$ row of \Cref{tab:ablation_pool}). The placements and weights used for the other architectures are listed in \Cref{tab:app-ours-hparams}.

\paragraph{Mean--disagreement decomposition.}
The preceding sweep shows that sufficiently strong cross-vulnerability training is
necessary for robustness to persist under EOT, but it leaves open an alternative
explanation: increasing $\lambda_c$ may primarily improve the attacked mean margin,
rather than reducing the transferability of adversarial failures across sampled
predictors.
We therefore examine how the predictor distribution changes across the same
$\lambda_c$ sweep.
For each input, we form the mean-gradient attacked point $x^\star$ used in our
mechanism analysis (\Cref{eq:mean-attack}) and measure the mean
correct-vs.-runner-up margin across the deployed pool, the standard deviation of
that margin across predictors, and the fraction of predictors that remain correct.
We also report the corresponding clean-side disagreement and a gradient
cancellation ratio
\[
    \rho_g
    =
    \frac{\left\|\mathbb{E}_{\psi}[g_\psi]\right\|}
         {\mathbb{E}_{\psi}\!\left[\left\|g_\psi\right\|\right]},
\]
where $g_\psi$ denotes the per-predictor margin gradient used in this diagnostic.
A smaller $\rho_g$ indicates less directional agreement among predictors: their
individual gradients cancel more strongly when averaged.

\begin{table}[t]
\caption{
Mean--disagreement decomposition across the cross-vulnerability weight $\lambda_c$.
Statistics are measured in the same CIFAR-10/ResNet-50 setting as the $\lambda_c$ ablation above, across an extended $\lambda_c$ sweep, at the mean-gradient attacked point $x^\star$.
Attack mean margin is the mean correct-vs.-runner-up margin across the deployed predictor pool at $x^\star$; negative values indicate that, on average across pool members, the correct-class logit is lower than the member-specific highest competing-class logit.
Attack margin std.\ is the corresponding cross-predictor standard deviation, and $p_{\mathrm{correct}}$ is the fraction of pool predictors that remain correct at $x^\star$.
Pred.\ Maj.-9 is obtained from each input's single-query correctness probability under nine independent predictor draws and then averaged over inputs.
The gradient cancellation ratio is $\rho_g=\|\mathbb{E}_{\psi}[g_\psi]\|/ 
\mathbb{E}_{\psi}[\|g_\psi\|]$; smaller values indicate greater directional inconsistency among predictor gradients.
}
\centering
\small
\setlength{\tabcolsep}{4.2pt}
\begin{tabular}{crrrrrrr}
    \toprule
        $\lambda_c$
        & Clean mean
        & Attack mean
        & Attack margin
        & Attack
        & Pred.\ Maj.-9
        & Clean
        & Grad.\ cancel.
        \\
        & margin
        & margin
        & std.
        & $p_{\mathrm{correct}}$
        &
        & disagreement
        & ratio $\rho_g$
        \\
        \midrule
        0
        & 9.188
        & $-3.616$
        & 1.082
        & 7.6\%
        & 6.3\%
        & 1.5\%
        & 0.757
        \\
        0.5
        & 7.734
        & $-0.153$
        & 0.149
        & 9.4\%
        & 0.9\%
        & 3.4\%
        & 0.722
        \\
        1
        & 7.100
        & $-0.168$
        & 0.194
        & 17.4\%
        & 4.8\%
        & 5.2\%
        & 0.710
        \\
        2
        & 4.855
        & $-0.080$
        & 0.324
        & 44.8\%
        & 43.1\%
        & 8.4\%
        & 0.667
        \\
        3
        & 2.711
        & $-0.084$
        & 0.400
        & 44.4\%
        & 43.8\%
        & 13.2\%
        & 0.606
        \\
        \bottomrule
    \end{tabular}

    \label{tab:lambda_mean_disagreement}
\end{table}

The two smallest weights are useful for separating effects that would otherwise be conflated.
At $\lambda_c=0$, the cross-vulnerability term is absent.
Although this model exhibits the largest \emph{absolute} attack-margin standard deviation in \Cref{tab:lambda_mean_disagreement}, its attacked mean is driven far into the incorrect region, to $-3.616$, and only $7.6\%$ of sampled predictors remain correct.
Thus, a large raw spread by itself is not the property targeted by \sysname:
without cross-vulnerability training, the variation is not organized so as to prevent the adversarial failure from being shared once the mean has moved far past the boundary.
This is consistent with the ablation above, where the $\lambda_c=0$ models can show substantial robustness before averaging but degrade strongly as stochastic
feedback is stabilized (\Cref{tab:app_stage_full}).

The $\lambda_c=0.5$ setting shows the complementary failure mode of an insufficient cross-vulnerability weight.
Here the attacked mean moves dramatically closer to the boundary, from $-3.616$ to $-0.153$, but the attack-margin standard deviation falls to $0.149$ and single-query correctness remains only $9.4\%$.
Hence, substantially reducing the displacement of the mean is not by itself sufficient to obtain the robustness observed at larger $\lambda_c$.
We view this as a low-weight transition regime: the cross-vulnerability term is already strong enough to alter the learned decision geometry, but not yet strong enough to consistently shape the predictor distribution into the adversarially useful cross-predictor structure targeted by the objective.
This also agrees with the non-monotonic low-weight behavior in the broader ablation above, where weak cross-vulnerability regularization can perturb the model without yet producing robustness that survives response averaging.

The transition from $\lambda_c=0.5$ to $\lambda_c=2$ more directly separates mean-side changes from cross-predictor effects.
Across these settings, the attacked mean remains close to the decision boundary ($-0.153$, $-0.168$, and $-0.080$), whereas the attack-margin standard deviation increases from $0.149$ to $0.194$ and then to $0.324$.
Over the same range, single-query correctness rises from $9.4\%$ to $17.4\%$ and then to $44.8\%$, with the predicted majority-of-nine correctness reaching $43.1\%$ at $\lambda_c=2$.
The gradient cancellation ratio also decreases from $0.722$ to $0.667$, indicating that the sampled predictors become less directionally aligned rather than merely sharing a uniformly weakened gradient.
Together, these measurements argue against an explanation in which the gain is explained by changes in the attacked mean margin alone: high sampled robustness appears only once the attacked predictor distribution develops substantial cross-predictor variation as well.

Increasing $\lambda_c$ further to $3$ raises the attack-margin standard
deviation from $0.324$ to $0.400$ and further lowers the gradient cancellation
ratio from $0.667$ to $0.606$, yet $p_{\mathrm{correct}}$ is essentially
unchanged ($44.8\%$ versus $44.4\%$).
At the same time, clean disagreement increases from $8.4\%$ to $13.2\%$ and
the clean mean margin decreases from $4.855$ to $2.711$.
This saturation illustrates the intended trade-off of the objective:
the goal is not to maximize predictor disagreement indiscriminately, but to
induce enough disagreement along adversarial directions while preserving
agreement on benign inputs.
Overall, the sweep indicates that $\lambda_c$ changes both the mean decision
geometry and the predictor distribution, but changes to the mean alone do not
explain the emergence of EOT-persistent robustness.
\subsubsection{Pool Size, Sampling Strategy, and Inference Cost}
\label{app:pool}
\label{sec:exp:ablation:pool}

\paragraph{Sampling implementations.} We compare two implementations of the learned posterior of \Cref{sec:method:construction}. Per-query sampling draws fresh adapter parameters for each request. Pool sampling draws $K$ predictors once and independently selects one member for each request. Both implementations answer each query with one predictor in a single forward pass, without voting or averaging. \Cref{tab:ablation_pool} compares their accuracy, latency, and storage requirements.

\paragraph{Pool size.} For $K\geq20$, clean and robust accuracy vary modestly: robust accuracy stays within $3.5$ points of per-query sampling across the evaluated attacks, above it under Square and slightly below it under NES. Small pools can be less representative of the learned distribution. We use $K=50$ for the CIFAR-10 evaluations, within the range where a larger pool yields little additional change. These results support implementing the learned distribution with a finite pool, which the analysis of \Cref{app:assumptions} covers as well.

\paragraph{Latency and storage.} At batch size $1$, pool sampling takes approximately $3.9$\,ms per query across the tested pool sizes, since each request evaluates only one predictor. Per-query sampling additionally draws and materializes the adapter updates online, increasing latency from $3.96$\,ms at $K=50$ to $8.36$\,ms. Each additional pool entry adds approximately $1$\,MB of disk storage. The complete deployment at $K=50$ occupies $163.18$\,MB, compared with $112.44$\,MB for per-query sampling and $90.06$\,MB for the frozen base alone. The pool therefore reduces serving latency while keeping the additional storage compact.

\paragraph{Comparison with Bayesian baselines.} The evaluated Adv-BNN and IG-BNN implementations aggregate multiple predictions per response and require $21.4$\,ms and $13.3$\,ms per query, respectively, and IG-BNN's stored particles occupy approximately $2.8$\,GB. Both sampling implementations of \sysname have lower measured latency, consistent with their use of a single predictor for each response. The configurations of the Bayesian baselines are given in \Cref{sec:app:baselines}.

\begin{table}[t]
\caption{Realizing the learned distribution at serving time (CIFAR-10, ResNet-50; $\ell_\infty$, $\epsilon=0.05$; one forward pass per query at batch size 1; single runs). \emph{per-query} draws a fresh predictor from the learned distribution for every query instead of routing among a pool; \emph{Undefended} is the base, listed as a reference point. \emph{Disk} is the on-disk footprint of the whole deployment: the frozen base ($90.06$\,MB), the trained adapter distribution, and the pool. NES is run at $m{=}1$; the undefended base is deterministic, so its two Square columns coincide.}
\label{tab:ablation_pool}
\footnotesize
\begin{center}
\begin{tabular}{lcccccc}
\toprule
\multirow{2}{*}{\raisebox{-0.2em}{$K$}}
& \multirow{2}{*}{\raisebox{-0.2em}{Clean}}
& \multicolumn{2}{c}{Square}
& \multirow{2}{*}{\raisebox{-0.2em}{NES}}
& \multirow{2}{*}[-0.2em]{\shortstack{Latency\\[-0.2em](ms/query)}}
& \multirow{2}{*}{\raisebox{-0.2em}{Disk (MB)}} \\
\cmidrule(lr){3-4}
 &  & $m{=}1$ & $m{=}30$ &  &  & \\
\midrule
 Undefended & 91.89 & \phantom{0}0.22 & \phantom{0}0.22 & 19.61 & 2.496 & \phantom{0}90.06 \\
\midrule
$5$        & 84.54 & 57.72 & 58.65 & 75.03 & 3.859 & 117.52 \\
$10$       & 87.85 & 59.34 & 56.83 & 70.73 & 3.866 & 122.59 \\
$20$       & 87.62 & 64.16 & 60.27 & 74.32 & 3.864 & 132.74 \\
$50$       & 88.71 & 64.57 & 61.52 & 73.37 & 3.958 & 163.18 \\
$100$      & 88.13 & 64.25 & 59.36 & 71.96 & 3.946 & 213.91 \\
per-query  & 88.29 & 62.36 & 58.05 & 74.60 & 8.355 & 112.44 \\
\bottomrule
\end{tabular}
\end{center}
\end{table}

\subsection{Composability with Adversarial Training}
\label{sec:exp:at}

Every configuration in \Cref{sec:exp} is built on a clean base. Adversarial training is the other established route to robustness, and a defender who already runs an adversarially trained network may prefer to build on it. This section checks that \sysname composes with such a network, which changes neither its training procedure nor the single forward pass that answers a query; it is a composability check rather than a full re-evaluation of every baseline.

\paragraph{Construction.} All AT rows of \Cref{tab:at_base} share one adversarially trained ResNet-50 checkpoint that we train on CIFAR-10. Each defense is rebuilt on this checkpoint with the configuration it uses on the clean base: RFD recomputes its noise calibration on the AT base, IG-BNN initializes its particles from it, and \sysname trains its adapters on it with the settings of \Cref{tab:app-ours-hparams}. We include RFD, which its authors also combine with adversarial training~\citep{rfd}, and IG-BNN, which is designed to start from an adversarially trained network; Adv-BNN already includes adversarial training in its main-table version (\Cref{sec:app:baselines}). The attacks, query budgets, and evaluation subsets are those of \Cref{sec:exp:main,sec:exp:adaptive}.

\paragraph{Results.} On the clean base the spread between defenses is wide and grows as the attacker averages more responses: under Square at $m{=}30$, \sysname retains $61.52\%$ against $18.86\%$ for RFD and $2.97\%$ for IG-BNN. On the AT base the same comparison is compressed to $92.35\%$, $91.79\%$, and $48.37\%$. The AT base raises every defense, and it raises RFD more than \sysname, so the two randomized defenses converge near saturation: under NES every AT-based configuration exceeds $93\%$, and under Square at $m{=}1$ both randomized defenses exceed $95\%$, whereas plain AT and IG-BNN+AT stay below $50\%$. \sysname+AT is at least as accurate as RFD+AT in every column, clean accuracy included, although these margins are within run-to-run variation; the AT base leaves little room for differences between the two, and the clean base is where the defenses differ. Adversarial training costs between $8$ and $12$ points of clean accuracy here, which is why the main configuration is reported on a clean base throughout \Cref{sec:exp}; a deployment that already runs an adversarially trained model can attach \sysname to it without modification and obtains the AT-base numbers of \Cref{tab:at_base}.

\begin{table}[t]
\caption{Clean and robust accuracy (\%) on the clean base and on a shared adversarially trained (AT) checkpoint (CIFAR-10, ResNet-50; $\ell_\infty$, $\epsilon=0.05$; single runs). Each pair of rows gives a defense on the clean base and the same defense rebuilt on the AT checkpoint; the AT row is the undefended AT checkpoint. Parenthesized values are the change relative to the same defense on the clean base. NES is run at $m{=}1$; Square is reported at $m{=}1$ and $m{=}30$ responses per point.}
\label{tab:at_base}
\footnotesize
\begin{center}
\begin{tabular}{@{}lcccc@{}}
\toprule
\multirow{2}{*}{\raisebox{-0.2em}{Defense}} 
& \multirow{2}{*}{\raisebox{-0.2em}{Clean}} 
& \multirow{2}{*}{\raisebox{-0.2em}{NES}} 
& \multicolumn{2}{c}{Square} \\
\cmidrule(lr){4-5}
 & & & $m{=}1$ & $m{=}30$ \\
\midrule
Undefended           & 91.89 & 19.61 & 0.22 & 0.22 \\
AT                   & 82.17 & 93.44 (+73.83) & 41.56 (+41.34) & 41.56 (+41.34) \\
\midrule
RFD                  & 90.60 & 72.78 & 39.08 & 18.86 \\
RFD +AT               & 80.46 & 97.67 (+24.89) & 95.59 (+56.51) & 91.79 (+72.93) \\
\midrule
IG-BNN               & 94.32 & 18.77 & 2.97 & 2.97 \\
IG-BNN +AT            & 82.46 & 94.09 (+75.32) & 48.37 (+45.40) & 48.37 (+45.40) \\
\midrule
\sysname             & 88.71 & 73.37 & 64.57 & 61.52 \\
\sysname+AT          & 80.61 & 97.69 (+24.32) & 95.75 (+31.18) & 92.35 (+30.83) \\
\bottomrule
\end{tabular}
\end{center}
\end{table}

\end{document}